\documentclass[11pt,a4paper]{amsart}
\usepackage[utf8]{inputenc}
\usepackage[numbers,sort]{natbib}

\usepackage[T1]{fontenc}
\usepackage{lmodern}
\usepackage{amsmath,amssymb,amsthm}
\usepackage[hmargin=2.6cm,vmargin=2.32cm]{geometry}
\usepackage{microtype}
\usepackage{xcolor,pgfplots}
\pgfplotsset{compat=1.12}
\usetikzlibrary{decorations.markings}
\usepackage[colorlinks=true,linkcolor=blue!60!black,urlcolor=blue!60!black,citecolor=blue!60!black]{hyperref}
\hypersetup{pdftitle={A sharp lower compactness bound and rigidity for static spherical shells},
  pdfauthor={H\aa kan Andr\'easson and Marcos Riojas}}

\newtheorem{theorem}{Theorem}[section]
\newtheorem{proposition}[theorem]{Proposition}
\newtheorem{lemma}[theorem]{Lemma}
\newtheorem{corollary}[theorem]{Corollary}
\newtheorem{definition}[theorem]{Definition}
\theoremstyle{remark}
\newtheorem{remark}[theorem]{Remark}

\newcommand{\eps}{\varepsilon}

\title[Compactness and rigidity of static shells]{A sharp lower compactness bound and rigidity for~static spherical shells}

\author{H\aa kan Andr\'easson}
\address{Mathematical Sciences, Chalmers University of Technology and University of Gothenburg, SE-412 96 G\"oteborg, Sweden}
\email{hand@chalmers.se}

\author{Marcos Riojas}
\address{Center for the Fundamental Laws of Nature, Harvard University, Cambridge, MA, USA}
\email{marcos\_riojas@fas.harvard.edu}

\date{}

\begin{document}
\raggedbottom
\widowpenalty=10000
\clubpenalty=10000
\displaywidowpenalty=10000
\emergencystretch=1.5em
\begin{abstract}
We study static, spherically symmetric shells around a Schwarzschild black hole or a regular centre. Suppose the energy density satisfies $\rho\ge0$ and the trace satisfies $T\ge\alpha\rho$ for a constant $\alpha>-1$. For finite shells supported on $[R_0,R_1]$ with $r^2p$ vanishing at both edges, we prove the sharp bound
\[
\Gamma=\sup_{R_0\le r\le R_1,\ r>0}\frac{2m(r)}r\ge\frac{2(1+\alpha)}{3+2\alpha}.
\]
Equality holds precisely when $m(r)=(1+\alpha)r/(3+2\alpha)$ and $p\equiv0$. For $-1<\alpha<0$ these shells are the self-similar Einstein clusters studied by Riojas and Strassler~\cite{Riojas:2026ytt,Riojas:2026mfu}. For $\alpha=0$ the unique equality profile is the null cluster of the hillingar black hole. For asymptotically flat shells of finite mass and unbounded support, the inequality is strict if $\liminf_{r\to\infty}r^3p\le0$. The proof uses a monotonicity formula for the Tolman--Oppenheimer--Volkoff equation and requires no change of sign of $p$. We prove $\Gamma>2/3$ for finite shells described by ordinary massless Vlasov distribution functions and realise the null cluster as a stationary, measure-valued weak solution of the massless Einstein--Vlasov system. For finite traceless shells with $p\ge0$ we bound the shell radii. If the shell surrounds a black hole of mass $M_0$, $R_0>3M_0$ and $\rho,p$ are continuous, we prove trapping of null geodesics in the matter. For a black hole surrounded by a finite shell with $p\ge0$ and $T\le0$, the Hawking temperature at infinity satisfies $T_\infty\ge1/(8\pi M)$, where $M$ is the total mass. Equality holds precisely for the hillingar black hole.
\end{abstract}

\maketitle

\section{Introduction}

How compact must a static, self-gravitating shell be? We study this question for the wide class of spherically symmetric shells with trace satisfying $T\ge\alpha\rho$ for some constant $\alpha>-1$. The corresponding question of an upper bound has a long history. Buchdahl \cite{Buchdahl:1959zz} proved that $2M/R\le8/9$ for a perfect fluid with non-increasing density. Andr\'easson \cite{Andreasson:2007ck} proved the bound
\begin{equation}\label{eq:upper}
\sup_{r>0}\frac{2m(r)}{r}\;\le\;\frac89 ,
\end{equation}
for static, spherically symmetric configurations with a regular centre satisfying $\rho\ge0$, $p\ge0$ and $p+2p_T\le\rho$. Here $m$ denotes the Hawking mass. The result requires neither isotropy nor monotonicity of the density. For another proof under additional hypotheses, including $p_T\ge0$, see Karageorgis and Stalker~\cite[Theorem~4.1]{Karageorgis:2007cy}.

The bound is sharp. An infinitely thin shell with $p=0$, $2p_T=\rho$ and $2M/R=8/9$ attains equality in the integrated formulation of the Tolman--Oppenheimer--Volkoff (TOV) equation \cite[Theorem~2]{Andreasson:2007ck}. Regular Einstein--Vlasov shells approaching this limit were constructed in \cite{Andreasson:2006ab}.

A lower bound on compactness requires some restriction on the matter, since a static star can be arbitrarily dilute. For instance, a nontrivial static configuration of massless Vlasov matter with compact spatial support must trap null geodesics. For regular configurations the numerical studies \cite{Andreasson:2015agw,Akbarian:2014gna} and \cite{Gundlach:2016noy} suggest lower thresholds of about $0.8$ and $0.7$, respectively, for the compactness
\begin{equation}\label{eq:Gamma}
\Gamma\mathrel{\mathop{:}}=\sup_{R_0\le r\le R_1,\ r>0}\frac{2m(r)}r.
\end{equation}
Here $R_0$ and $R_1$ are the inner and outer radii of the shell, with $R_1=\infty$ for unbounded support. For shells surrounding a Schwarzschild black hole, the numerical results of \cite{Andreasson:2021lsh} suggest that $\Gamma$ approaches $2/3$ from above as the shell approaches the photon sphere of the black hole. The strict inequality $\Gamma>2/3$ was conjectured in \cite[Sec.~5]{Andreasson:2021lsh}.

Hod \cite{Hod:2007dm,Hod:2014ena} derived lower bounds on $\Gamma$ for regular horizonless configurations. His argument in~\cite[Eqs.~(19)--(22)]{Hod:2014ena} relies on a change of sign of $r^2p$ and therefore does not apply directly to massless Vlasov shells, for which the radial pressure $p$ is everywhere non-negative. For a comparison with the results of Hod \cite{Hod:2007dm,Hod:2014ena} and Bondi \cite{Bondi99}, see Section~\ref{sec:hod}.

Riojas and Strassler \cite{Riojas:2026ytt,Riojas:2026mfu} studied a black hole of mass $M_0$ surrounded by an ``ocean'' of massless particles on circular null orbits, the \emph{hillingar black hole}. The ocean is an Einstein cluster \cite{Einstein:1939ms} of null particles with $p=0$, $2p_T=\rho=1/(12\pi r^2)$, $m(r)=r/3$ for $3M_0<r<3M$, where $M$ is the total mass. Thus $2m(r)/r=2/3$ throughout the ocean.

Using a phase-plane method developed further here, Riojas~\cite[Sec.~5.2.1]{Riojas:2026god} showed how to derive the static Israel junction conditions for spherical shells from the limiting anisotropic TOV equation. Independently, Andr\'easson and Sarbach~\cite{AS} established the Israel junction conditions for Einstein--Vlasov shells in the limit of vanishing relative thickness.

For an infinitely thin traceless shell of radius $R$ separating Schwarzschild masses $0\le m_-<m_+$, the junction conditions give $2m_+/R>2/3$ (Section~\ref{sec:thin}). Our main result extends the lower bound to shells of arbitrary thickness.

\begin{theorem}[informal]
Let a static, spherically symmetric shell around a Schwarzschild black hole or a regular centre satisfy $\rho\ge0$ and $T\ge\alpha\rho$ a.e.\ for some constant $\alpha>-1$. Suppose that $r^2p$ vanishes at each finite edge. For unbounded support assume also asymptotic flatness, finite total mass and $\liminf_{r\to\infty}r^3p(r)\le0$. Then
\[
\Gamma\ge 2\nu_\alpha=\frac{2(1+\alpha)}{3+2\alpha}.
\]
The inequality is strict for unbounded support. For finite shells the bound is sharp, with equality if and only if $m(r)=\nu_\alpha r$ and $p\equiv0$ throughout the shell. For $-1<\alpha<0$ these are self-similar Einstein clusters with squared circular speed $1+\alpha$ (Section~\ref{sec:HBH}).

Taking $\alpha=0$ gives $\Gamma\ge2/3$ for $T\ge0$, with equality if and only if the shell is the null cluster. In this case every radius $r\in[3M_0,3M]$ admits a circular null geodesic, so the entire shell is an \emph{extended photon sphere}, as studied in~\cite{Riojas:2026ytt,Riojas:2026mfu} and characterised in~\cite[Eq.~(A.7)]{Riojas:2026god}.
\end{theorem}

\enlargethispage{14pt}
The precise statement is Theorem~\ref{thm:main}. For the limiting curves in Figures~\ref{fig:portrait} and~\ref{fig:trace-flow}, the slope $dQ/d\nu$ at $Q=4\pi r^2p=0$ is positive for $m/r<\nu_\alpha$ and negative for $m/r>\nu_\alpha$. More generally, for shells of arbitrary finite thickness, $r^2p$ cannot leave zero and return to it unless $m/r>\nu_\alpha$ somewhere in the shell. Indeed, if $m/r\le\nu_\alpha$ throughout the shell, then $r^3e^{2\mu+\lambda}p$ is non-decreasing, where $\mu$ and $\lambda$ are the metric functions in \eqref{eq:metric}. The boundary conditions force this quantity to vanish, and the same identity determines the equality profile. The argument requires no change of sign of $p$ and applies in particular to massless Vlasov matter.

For finite shells generated by ordinary massless Vlasov distribution functions we prove $\Gamma>2/3$ (Corollary~\ref{cor:vlasov}), settling the conjecture of \cite{Andreasson:2021lsh}. For finite traceless shells with $p\ge0$, Lemma~\ref{lem:edge} gives
\[
 3M_0\le R_0<R_1\le3M .
\]
For the shells of \cite{Andreasson:2021lsh}, Corollary~\ref{cor:photon} yields a stable photon sphere in the matter, in addition to the photon spheres at $3M_0$ and $3M$.

When $p\equiv0$ and $2p_T\le\rho$, we obtain the complementary bound $\Gamma\le2/3$ (Proposition~\ref{prop:upper}). We compare the bounds with those for infinitely thin shells in Section~\ref{sec:thin}, realise the null cluster as a weak solution of the Einstein--Vlasov system in Section~\ref{sec:nc}, and prove a sharp lower bound for the Hawking temperature in Section~\ref{sec:temp}.

\section{Preliminaries}\label{sec:prelim}

\subsection{Static spherically symmetric spacetimes}

\begingroup
\setlength{\abovedisplayskip}{4pt plus 2pt minus 2pt}
\setlength{\belowdisplayskip}{4pt plus 2pt minus 2pt}
We use units $G=c=1$ and write the metric of a static spherically symmetric spacetime in Schwarzschild coordinates as
\begin{equation}\label{eq:metric}
ds^2=-e^{2\mu(r)}dt^2+e^{2\lambda(r)}dr^2+r^2\big(d\theta^2+\sin^2\theta\,d\varphi^2\big).
\end{equation}
The energy--momentum tensor is $T^\mu{}_\nu={\rm diag}(-\rho,p,p_T,p_T)$, with energy density $\rho$, radial pressure $p$, tangential pressure $p_T$ and trace $T\mathrel{:=}T^\mu{}_\mu$. The Einstein equations are
\begin{align}
e^{-2\lambda}(2r\lambda'-1)+1&=8\pi r^2\rho,\label{eq:E1}\\
e^{-2\lambda}(2r\mu'+1)-1&=8\pi r^2p,\label{eq:E2}
\end{align}
together with an equation for $p_T$ which is equivalent, given \eqref{eq:E1}--\eqref{eq:E2}, to the anisotropic TOV equation
\begin{equation}\label{eq:TOV}
p'=-(\rho+p)\,\mu'-\frac2r\,(p-p_T).
\end{equation}
\endgroup
Equation \eqref{eq:E1} is solved by
\begin{equation}\label{eq:lambda}
e^{-2\lambda(r)}=1-\frac{2m(r)}{r},\qquad m(r)=M_0+\int_{r_{\rm in}}^r4\pi s^2\rho(s)\,ds ,
\end{equation}
where either $r_{\rm in}=0$ and $M_0=0$ (regular centre) or $r_{\rm in}=2M_0>0$ and the region $2M_0<r<R_0$ is the exterior of a Schwarzschild black hole of mass $M_0$. From \eqref{eq:E2},
\begin{equation}\label{eq:mu'}
\mu'=\frac{m+4\pi r^3p}{r(r-2m)} .
\end{equation}
We call a configuration a finite \emph{shell} if $\rho$ vanishes outside a bounded interval $[R_0,R_1]$ and $[R_0,R_1]$ is the smallest such interval. We refer to $R_0$ as the \emph{inner edge} and to $R_1$ as the \emph{outer edge} of the shell. At a regular centre with bounded density, $m=O(r^3)$, hence $2m/r\to0$. A vacuum core is allowed. We take all stresses to vanish outside the shell. Outside $R_1$ the metric is Schwarzschild with mass $M=m(R_1)$, the ADM mass. For unbounded support we take $M=\lim_{r\to\infty}m(r)$. Asymptotic flatness fixes $\mu(\infty)=0$.

\subsection{Photon spheres}\label{sec:photon}

By spherical symmetry we may take a null geodesic in the equatorial plane. With $E=e^{2\mu}\dot t$ and $\ell=r^2\dot\varphi$ the conserved energy and angular momentum, and dots denoting derivatives with respect to an affine parameter, the null condition gives
\begin{equation}\label{eq:nullgeo}
e^{2(\mu+\lambda)}\dot r^2=E^2-\ell^2h(r),\qquad h(r)\equiv\frac{e^{2\mu(r)}}{r^2}.
\end{equation}
A circular null geodesic at $r=r_\gamma$ requires $E^2=\ell^2h(r_\gamma)$ and $h'(r_\gamma)=0$, and conversely these conditions suffice by the radial geodesic equation \cite{Chandrasekhar,Cardoso:2008bp,Hod:2011aa}. We call the corresponding sphere a \emph{photon sphere}. By \eqref{eq:mu'}, its defining condition $r\mu'=1$ is equivalent to
\begin{equation}\label{eq:N}
N(r)\equiv\frac2r\big(r-3m-4\pi r^3p\big)=0 ,
\end{equation}
and in general
\begin{equation}\label{eq:h'}
h'(r)=\frac{2h}{r}\,(r\mu'-1)=-\frac{h(r)\,N(r)}{r-2m(r)} .
\end{equation}
At a strict local minimum of $h$, nearby null geodesics with $E^2/\ell^2$ slightly above the minimum are confined to a neighbourhood of the circular orbit by \eqref{eq:nullgeo}. We call this orbit \emph{stable}. At a strict local maximum arbitrarily small perturbations can take the geodesic out of a fixed neighbourhood, so the orbit is \emph{unstable}. In Schwarzschild spacetime $h=(1-2M/r)/r^2$ has a single maximum at $r=3M$.

Hod \cite{Hod:2017zpi} obtained $8\pi r^2(\rho+p_T)=1$ at a degenerate light ring and studied regions of isotropic matter admitting a circular null geodesic at every radius \cite{Hod:2025bsf}. For anisotropic matter, the conditions obtained in~\cite[Eq.~(A.7)]{Riojas:2026god} are $4\pi r^2p=1-3m/r$ and $8\pi r^2(\rho+p_T)=1$ a.e.\ in such a region. This includes the null cluster, for which $p=0$ and $2p_T=\rho$.

\subsection{The massless Einstein--Vlasov system and its static shells}\label{sec:EV}

The Einstein--Vlasov system describes an ensemble of collisionless particles interacting only through the gravitational field they generate \cite{Andreasson:2011ng}. For massless particles in the static spherically symmetric setting the distribution function $f=f(r,w,L)$ depends on the area radius $r$, the radial momentum $w$ and the square of the angular momentum $L$, and the matter quantities are
\begin{equation}\label{eq:matter}
\rho=\frac{\pi}{r^2}\int_{-\infty}^\infty\!\!\int_0^\infty\eps f\,dL\,dw,\quad
p=\frac{\pi}{r^2}\int\!\!\int\frac{w^2}{\eps}f\,dL\,dw,\quad
p_T=\frac{\pi}{2r^4}\int\!\!\int\frac{L}{\eps}f\,dL\,dw,
\end{equation}
with $\eps=\sqrt{w^2+L/r^2}$. Since $\eps^2=w^2+L/r^2$,
\begin{equation}\label{eq:traceless}
\rho-p-2p_T=\frac{\pi}{r^2}\int\!\!\int\frac{\eps^2-w^2-L/r^2}{\eps}f\,dL\,dw=0.
\end{equation}
Thus massless Vlasov matter is traceless. The static Vlasov equation is satisfied by any $f=\Phi(E,L)$ with $E=e^{\mu}\eps$, and the ansatz
\begin{equation}\label{eq:ansatz}
\Phi(E,L)=(E_0-E)_+^k\,(L-L_0)_+^l,\qquad k\ge0,\ l\ge\tfrac12,\ E_0>0,\ L_0>0,
\end{equation}
was used in \cite{Andreasson:2021lsh} to construct static shells surrounding a Schwarzschild black hole. As in \cite[Sec.~2]{Andreasson:2021lsh}, we use \eqref{eq:ansatz} on the selected trapped component of phase space and set $f=0$ on the other components. The same values of $(E,L)$ may also occur near the horizon or at large radii. For $k=0$ the first factor denotes $\mathbf{1}_{\{E<E_0\}}$.

\begin{proposition}[{\cite[Sec.~2, Lemma~3.3, Theorems~3.5 and~3.10, Remark~3.7]{Andreasson:2021lsh}}]\label{prop:A21}
For each $M_0>0$, the ansatz \eqref{eq:ansatz} with $k=0$ and $l=1/2$ gives a family of static solutions of the massless Einstein--Vlasov system surrounding a Schwarzschild black hole of mass $M_0$. For sufficiently large $L_0$ the matter is supported on a shell $[R_0,R_1]$ with $3M_0<R_0<R_1<\infty$. The exterior is Schwarzschild with mass $M=m(R_1)$. The matter quantities $\rho,p,p_T$ are continuous, $p$ is $C^1$ on $[R_0,R_1]$, $\rho\ge0$, $p>0$ on $(R_0,R_1)$ and $p(R_0)=p(R_1)=0$. Moreover $\Gamma<8/9$.
\end{proposition}

The inner edge is the larger root of $e^{\mu(r)}\sqrt{L_0}/r=E_0$ in the inner Schwarzschild region. For this family, $R_0\to\infty$ and $\Gamma\to8/9$ as $L_0\to\infty$ at fixed $M_0$ \cite[Lemma~3.2 and Theorem~3.10]{Andreasson:2021lsh}. For a regular centre see \cite[Remark~3.8]{Andreasson:2021lsh} and \cite{Andreasson:2015agw}.

\subsection{Einstein clusters and the null cluster}\label{sec:HBH}

An \emph{Einstein cluster} \cite{Einstein:1939ms} is a static configuration of particles on circular orbits, hence with vanishing radial pressure. For related horizonless solutions see \cite{Boehmer:2007az,Florides,Joshi:2011zm}. Comer and Katz \cite{Comer:1993rx} constructed thick Einstein shells around black holes in 1993. For related anisotropic fluid models of black holes in galactic dark matter haloes see Cardoso et al.~\cite{Cardoso:2021wlq,Cardoso:2022whc}. See also \cite{Igata:2022rcm,Maeda:2024tsg}.

Riojas and Strassler \cite{Riojas:2026ytt,Riojas:2026mfu} studied the self-similar family of Einstein clusters surrounding a Schwarzschild black hole and its null limit. With $p=0$ the TOV equation \eqref{eq:TOV} reduces to
\begin{equation}\label{eq:cluster}
2p_T=\rho\,\frac{m}{r-2m}.
\end{equation}
For particles with constant circular speed $v$ as measured by static observers, $2p_T=v^2\rho$. Hence, almost everywhere in the matter,
\[
 \frac{m(r)}r=\frac{v^2}{1+2v^2},\qquad
 r\mu'=v^2,\qquad T=(v^2-1)\rho .
\]
In particular, $e^{2\mu}$ is proportional to $r^{2v^2}$ throughout a connected matter layer. For $0<v<1$ these are the self-similar Einstein clusters that occur in the equality case of Theorem~\ref{thm:main}.

\begin{figure}[!htbp]
\centering
\begin{tikzpicture}[x=.0262\linewidth,y=.0262\linewidth,
  leader/.style={black!75,line width=.48pt,preaction={draw=white,line width=1.55pt}},
  endpoint/.style={circle,fill=black,draw=white,line width=.42pt,inner sep=1.04pt},
  annotation/.style={font=\small,inner sep=0pt},
  ray/.style={draw=photon,line width=.66pt,->,>=stealth}]
\definecolor{photon}{RGB}{154,88,16}
\definecolor{ocean}{RGB}{239,173,46}
\path[use as bounding box] (-18.9,-6.12) rectangle (18.9,6.12);
\fill[even odd rule,ocean!11] (0,0) circle[radius=6] (0,0) circle[radius=3];
\foreach \rad/\ini in {3.32/15,3.84/134,4.48/61,5.16/179,5.68/99}{
  \draw[photon!43,line width=.36pt] (0,0) circle[radius=\rad];
  \foreach \angle in {0,180}{
    \draw[ray] ({\ini+\angle}:\rad) arc[start angle={\ini+\angle},delta angle=44,radius=\rad];
    \draw[ray] ({\ini+\angle+138}:\rad) arc[start angle={\ini+\angle+138},delta angle=-44,radius=\rad];
  }
}
\draw[black!79,line width=.6pt] (0,0) circle[radius=6] (0,0) circle[radius=3];
\fill[black] (0,0) circle[radius=2];
\node[font=\small,text=white] at (0,0) {$M_0$};
\draw[leader] (-8.05,3.0) -- (-6.85,3.0) -- (148:3) node[endpoint] {};
\draw[leader] (-8.05,-3.0) -- (-6.85,-3.0) -- (208:2) node[endpoint] {};
\draw[leader] (8.05,3.0) -- (30:6) node[endpoint] {};
\draw[leader] (8.05,-3.0) -- (6.64,-3.0) -- (-29:4.8) node[endpoint] {};
\node[annotation,anchor=east,align=right] at (-8.57,3.0) {Inner edge\\$r=3M_0$};
\node[annotation,anchor=east,align=right] at (-8.57,-3.0) {Horizon\\$r=2M_0$};
\node[annotation,anchor=west,align=left] at (8.57,3.0) {Outer edge\\$r=3M$};
\node[annotation,anchor=west,align=left] at (8.57,-3.0) {Extended photon sphere\\$2m/r=2/3$};
\end{tikzpicture}
\caption{The hillingar black hole with $M=2M_0$. Throughout $[3M_0,3M]$ we have $2m/r=2/3$ and $p=0$. Every radius in this interval admits circular null orbits.}\label{fig:hbh}
\end{figure}
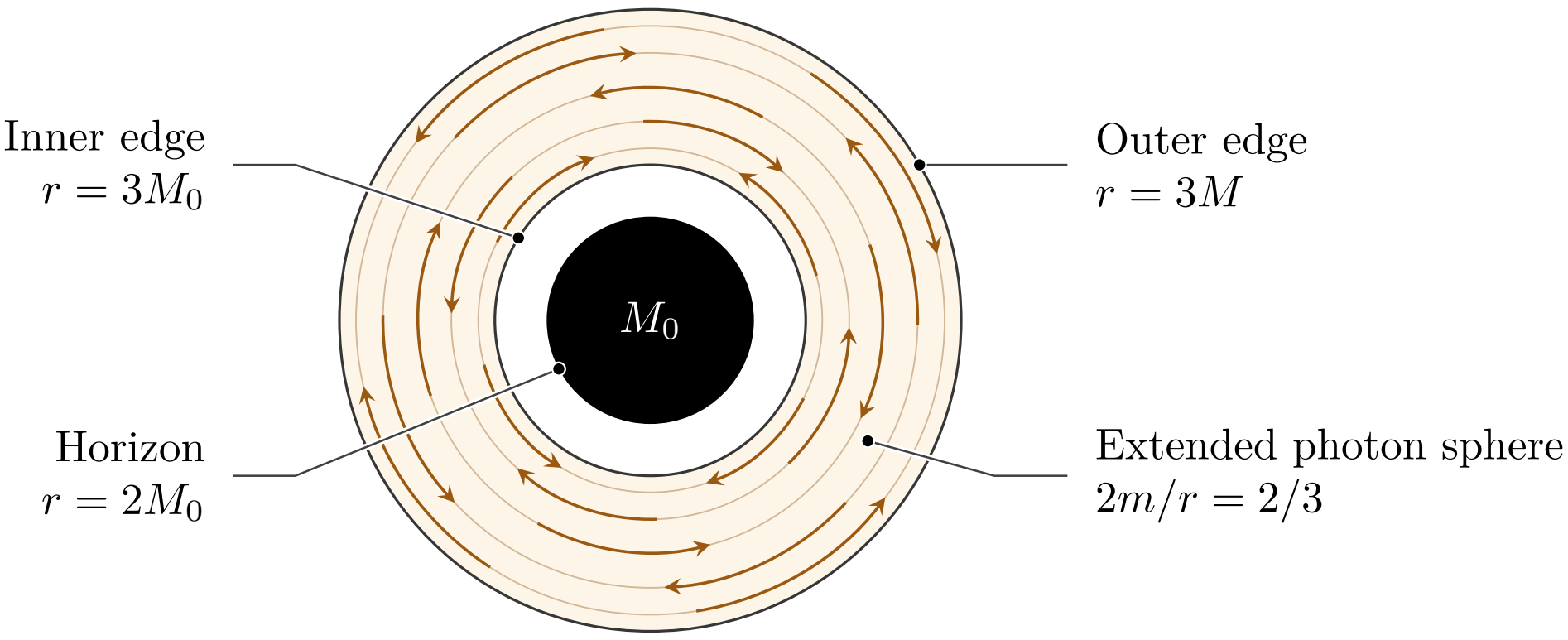

In a traceless layer with $p=0$ we have $2p_T=\rho$, so $m(r)=r/3$ almost everywhere on $\{\rho>0\}$. For a single such layer with interior mass $M_0>0$ and total mass $M$, continuity of $m$ therefore places the edges at $3M_0$ and $3M$. Equation \eqref{eq:mu'} gives $\mu'=1/r$ in the layer. Since $\mu(\infty)=0$, matching to the exterior Schwarzschild metric gives $e^{2\mu(3M)}=1/3$. Thus, for $3M_0<r<3M$,
\begin{equation}\label{eq:NC}
m(r)=\frac r3,\qquad\rho=2p_T=\frac{1}{12\pi r^2},\qquad p=0,\qquad e^{2\mu(r)}=\frac{r^2}{27M^2},\qquad e^{-2\lambda}=\frac13 .
\end{equation}
This is the \emph{null cluster} of \cite{Riojas:2026ytt}. Its massless particles move on circular null orbits, each at the photon sphere of the mass interior to it. Together with the central black hole and the exterior vacuum it forms the \emph{hillingar black hole} \cite{Riojas:2026god,Riojas:2026ytt,Riojas:2026mfu} (Figure~\ref{fig:hbh}). The same layer metric follows from \cite[Eq.~(29)]{Joshi:2011zm} at boundary compactness $2/3$, with a singular centre. For the case with a black hole see also \cite{DiFilippo:2024poc,Maeda:2024tsg}. At $r=3M_0$ and $r=3M$, the functions $\mu$, $\lambda$ and $\mu'$ agree with their vacuum values. The induced metric and the extrinsic curvature are therefore continuous across each edge, so no surface layer is needed. In proper radial distance $d\eta=e^\lambda dr$ the metric is $C^1$ across both edges, and $dh/d\eta=e^{-\lambda}h'$ vanishes there. Throughout the ocean $2m(r)/r=2/3$ and $N\equiv0$, so the photon sphere extends over an interval of finite width.

\newpage
\begingroup
\setlength{\textfloatsep}{10pt plus 1pt minus 1pt}
\setlength{\abovedisplayskip}{4pt plus 1pt minus 1pt}
\setlength{\belowdisplayskip}{4pt plus 1pt minus 1pt}
\section{The TOV equation in compactness variables}\label{sec:tov}

We supplement the variables $\nu,q,z$ of Sorkin, Wald and Zhang~\cite{Sorkin:1981wd} with the radial pressure variable $Q$ used in~\cite[Eq.~(5.27)]{Riojas:2026god}.
\begin{equation}\label{eq:vars}
\nu\equiv\frac{m(r)}{r},\qquad q\equiv4\pi r^2\rho,\qquad Q\equiv4\pi r^2p,\qquad z\equiv\ln r .
\end{equation}
Thus $q=m'$ and $\Gamma=\sup2\nu$. For the pressure and photon-sphere identities below, see also Hod~\cite[Eqs.~(13)--(14)]{Hod:2014ena}.

\begin{lemma}\label{lem:tov}
Let $\rho,p_T$ be bounded and $p$ absolutely continuous on an interval on which $2m<r$, and suppose \eqref{eq:TOV} holds a.e. Then, a.e.,
\begin{align}
\frac{d\nu}{dz}&=q-\nu,\label{eq:dnu}\\
\frac{dQ}{dz}&=8\pi r^2p_T-\frac{(q+Q)(\nu+Q)}{1-2\nu}.\label{eq:dQgen}
\end{align}
Writing $T=-\rho+p+2p_T$, we have $8\pi r^2p_T=q-Q+4\pi r^2T$ and hence
\begin{equation}\label{eq:dQ}
\frac{dQ}{dz}=\frac{q(1-3\nu)}{1-2\nu}+4\pi r^2T-B\,Q,\qquad B\equiv\frac{q+Q+1-\nu}{1-2\nu} .
\end{equation}
In these variables the photon-sphere function \eqref{eq:N} is
\begin{equation}\label{eq:Nvars}
N=2\,(1-3\nu-Q).
\end{equation}
\end{lemma}

\begin{proof}
Since $d/dz=r\,d/dr$, we have $d\nu/dz=q-\nu$ and $dQ/dz=2Q+4\pi r^3p'$ a.e. Substitution of \eqref{eq:TOV} and \eqref{eq:mu'} gives \eqref{eq:dQgen}. The trace identity yields \eqref{eq:dQ}, and \eqref{eq:Nvars} follows from \eqref{eq:N}.
\end{proof}

The limiting curves of~\cite[Sec.~5.2.1]{Riojas:2026god} motivate Theorem~\ref{thm:main}. For $T=\alpha\rho$ with $\alpha>-1$, divide \eqref{eq:dQ} by \eqref{eq:dnu} where $q\ne\nu$. At fixed $(\nu,Q)$ with $Q>0$, letting $p/\rho=Q/q\to0$ gives the limiting slope and its integral curves
\[
 (1-2\nu)\,\tfrac{dQ}{d\nu}=1+\alpha-(3+2\alpha)\nu-Q,\qquad Q=(3+2\alpha)\nu-(2+\alpha)+C\sqrt{1-2\nu}.
\]
Eliminating $C$ between two distinct zeros $\nu_\pm=m_\pm/R$ of one such curve recovers the static Israel matching relation \eqref{eq:thin} \cite[Eqs.~(5.38)--(5.41)]{Riojas:2026god}. At a zero of $Q$ the slope is
\[
 \left.\frac{dQ}{d\nu}\right|_{Q=0}
 =\frac{(3+2\alpha)(\nu_\alpha-\nu)}{1-2\nu},\qquad
 \nu_\alpha=\frac{1+\alpha}{3+2\alpha}.
\]
Thus if $Q>0$ between two distinct zeros, then $\nu_-<\nu_\alpha<\nu_+$, giving $2m_+/R>2\nu_\alpha$ (see Figure~\ref{fig:portrait} for $\alpha=0$ and Figure~\ref{fig:trace-flow} for $\alpha=-1/2$). As $2m_+/R\downarrow2\nu_\alpha$, the zeros coalesce at $(\nu_\alpha,0)$. These fixed points correspond to the self-similar Einstein clusters of Section~\ref{sec:HBH} ($-1<\alpha<0$) and the null cluster ($\alpha=0$), both continuum limits of nested shells~\cite[Secs.~5.3.1 and~5.5.2]{Riojas:2026god}.

\par\endgroup
\newpage
\begingroup
\setlength{\intextsep}{9pt plus 1pt minus 1pt}
\setlength{\textfloatsep}{9pt plus 1pt minus 1pt}
\setlength{\abovedisplayskip}{5pt plus 1pt minus 1pt}
\setlength{\belowdisplayskip}{5pt plus 1pt minus 1pt}
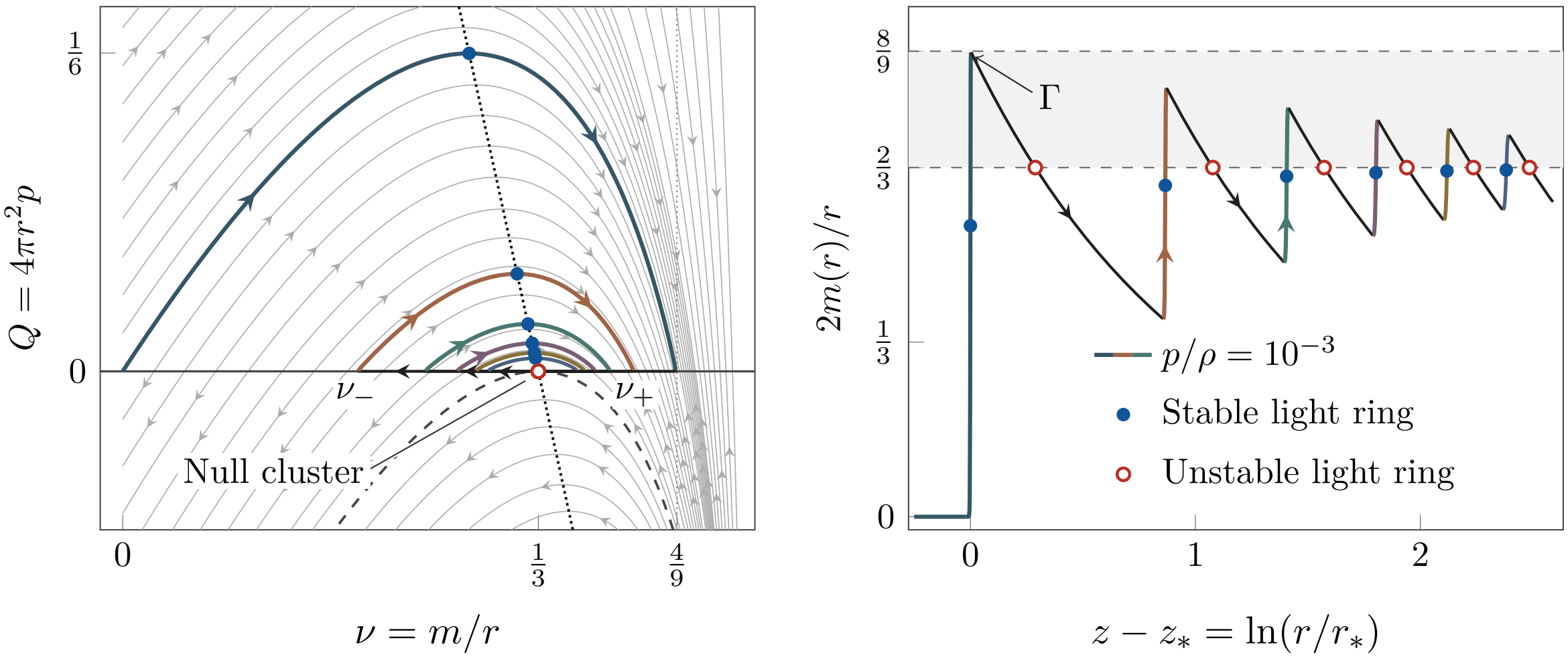
\begin{figure}[!htbp]
\centering
\begin{tikzpicture}[
  one arrow/.style={postaction={decorate},decoration={markings,mark=at position #1 with {\arrow{stealth}}}},
  two arrows/.style 2 args={postaction={decorate},decoration={markings,
      mark=at position #1 with {\arrow{stealth}},mark=at position #2 with {\arrow{stealth}}}}]
\definecolor{trackouter}{HTML}{355667}
\definecolor{trackclay}{HTML}{A06446}
\definecolor{tracksea}{HTML}{487870}
\definecolor{trackheath}{HTML}{7B5F76}
\definecolor{trackstraw}{HTML}{8A7139}
\definecolor{trackslate}{HTML}{4D627F}
\definecolor{stablering}{RGB}{16,84,153}
\definecolor{unstablering}{RGB}{186,47,35}
\pgfplotsset{
  shellaxes/.style={width=.409\textwidth,height=.327\textwidth,scale only axis,
    tick pos=left, tick label style={font=\small}, label style={font=\small},
    tick style={black!65}, axis line style={black!70},clip=true,
    every axis x label/.style={at={(axis description cs:.5,-.135)},anchor=north},
    ylabel style={yshift=-1pt}},
  stream/.style={black!32,line width=.31pt,samples=46},
  orbit/.style={black,line width=.85pt,line join=round,no markers},
  stable/.style={only marks,mark=*,mark size=1.64pt,mark options={draw=stablering,fill=stablering,line width=.52pt}},
  unstable/.style={only marks,mark=*,mark size=1.77pt,mark options={draw=unstablering,fill=white,line width=.85pt}}
}
\begin{axis}[shellaxes,name=flow,xmin=-.018,xmax=.507,ymin=-.083,ymax=.191,
  xlabel={$\nu=m/r$},ylabel={$Q=4\pi r^2 p$},
  xtick={0,0.333333,0.444444},xticklabels={$0$,$\frac13$,$\frac49$},
  ytick={0,0.166667},yticklabels={$0$,$\frac16$}]
\addplot[stream,one arrow=0.190,domain=0.3973701:0.311741] {3*x-2+1.6*sqrt(1-2*x)};
\addplot[stream,one arrow=0.573,domain=0.4132867:0.2771853] {3*x-2+1.626*sqrt(1-2*x)};
\addplot[stream,two arrows={.30}{.72},domain=0.4241906:0.2451372] {3*x-2+1.655*sqrt(1-2*x)};
\addplot[stream,two arrows={.30}{.72},domain=0.4313031:0.21875] {3*x-2+1.681*sqrt(1-2*x)};
\addplot[stream,two arrows={.30}{.72},domain=0.4367613:0.1944752] {3*x-2+1.706*sqrt(1-2*x)};
\addplot[black!72, dashed, line width=.72pt,samples=115,domain=0.441477:0.1698563] {3*x-2+sqrt(3)*sqrt(1-2*x)};
\addplot[stream,one arrow=0.629,domain=0.2760173:0.152222] {3*x-2+1.751*sqrt(1-2*x)};
\addplot[stream,one arrow=0.625,domain=0.2760173:0.3759825] {3*x-2+1.751*sqrt(1-2*x)};
\addplot[stream,one arrow=0.629,domain=0.4444444:0.3759825] {3*x-2+1.751*sqrt(1-2*x)};
\addplot[stream,one arrow=0.392,domain=0.247224:0.1349229] {3*x-2+1.769746*sqrt(1-2*x)};
\addplot[stream,two arrows={.24}{.75},domain=0.247224:0.3901091] {3*x-2+1.769746*sqrt(1-2*x)};
\addplot[stream,one arrow=0.392,domain=0.4470769:0.3901091] {3*x-2+1.769746*sqrt(1-2*x)};
\addplot[stream,one arrow=0.775,domain=0.2086871:0.1071861] {3*x-2+1.8*sqrt(1-2*x)};
\addplot[stream,two arrows={.24}{.75},domain=0.2086871:0.4046463] {3*x-2+1.8*sqrt(1-2*x)};
\addplot[stream,one arrow=0.775,domain=0.4508139:0.4046463] {3*x-2+1.8*sqrt(1-2*x)};
\addplot[stream,one arrow=0.539,domain=0.1801904:0.0845005] {3*x-2+1.824829*sqrt(1-2*x)};
\addplot[stream,two arrows={.24}{.75},domain=0.1801904:0.4131428] {3*x-2+1.824829*sqrt(1-2*x)};
\addplot[stream,one arrow=0.539,domain=0.4534993:0.4131428] {3*x-2+1.824829*sqrt(1-2*x)};
\addplot[stream,one arrow=0.302,domain=0.1535003:0.0621246] {3*x-2+1.849324*sqrt(1-2*x)};
\addplot[stream,two arrows={.24}{.75},domain=0.1535003:0.4198332] {3*x-2+1.849324*sqrt(1-2*x)};
\addplot[stream,one arrow=0.302,domain=0.4558756:0.4198332] {3*x-2+1.849324*sqrt(1-2*x)};
\addplot[stream,one arrow=0.685,domain=0.1280064:0.0400028] {3*x-2+1.873499*sqrt(1-2*x)};
\addplot[stream,two arrows={.24}{.75},domain=0.1280064:0.4253273] {3*x-2+1.873499*sqrt(1-2*x)};
\addplot[stream,one arrow=0.685,domain=0.4579976:0.4253273] {3*x-2+1.873499*sqrt(1-2*x)};
\addplot[stream,one arrow=0.448,domain=0.1006725:0.01567] {3*x-2+1.9*sqrt(1-2*x)};
\addplot[stream,two arrows={.24}{.75},domain=0.1006725:0.4304386] {3*x-2+1.9*sqrt(1-2*x)};
\addplot[stream,one arrow=0.448,domain=0.4601078:0.4304386] {3*x-2+1.9*sqrt(1-2*x)};
\addplot[stream,one arrow=0.211,domain=0.0746368:0] {3*x-2+1.925617*sqrt(1-2*x)};
\addplot[stream,two arrows={.24}{.75},domain=0.0746368:0.4346963] {3*x-2+1.925617*sqrt(1-2*x)};
\addplot[stream,one arrow=0.211,domain=0.4619638:0.4346963] {3*x-2+1.925617*sqrt(1-2*x)};
\addplot[stream,one arrow=0.595,domain=0.0496848:0] {3*x-2+1.950385*sqrt(1-2*x)};
\addplot[stream,two arrows={.24}{.75},domain=0.0496848:0.4383148] {3*x-2+1.950385*sqrt(1-2*x)};
\addplot[stream,one arrow=0.595,domain=0.4636101:0.4383148] {3*x-2+1.950385*sqrt(1-2*x)};
\addplot[stream,one arrow=0.358,domain=0.0251665:0] {3*x-2+1.974842*sqrt(1-2*x)};
\addplot[stream,two arrows={.24}{.75},domain=0.0251665:0.4415] {3*x-2+1.974842*sqrt(1-2*x)};
\addplot[stream,one arrow=0.358,domain=0.4651105:0.4415] {3*x-2+1.974842*sqrt(1-2*x)};
\addplot[stream,one arrow=0.733,domain=0:0.4465816] {3*x-2+2.02*sqrt(1-2*x)};
\addplot[stream,one arrow=0.741,domain=0.4676016:0.4465816] {3*x-2+2.02*sqrt(1-2*x)};
\addplot[stream,one arrow=0.504,domain=0:0.2396227] {3*x-2+2.04*sqrt(1-2*x)};
\addplot[stream,one arrow=0.504,domain=0.296244:0.4485624] {3*x-2+2.04*sqrt(1-2*x)};
\addplot[stream,one arrow=0.504,domain=0.4686044:0.4485624] {3*x-2+2.04*sqrt(1-2*x)};
\addplot[stream,one arrow=0.275,domain=0:0.187315] {3*x-2+2.06*sqrt(1-2*x)};
\addplot[stream,one arrow=0.275,domain=0.3303294:0.4504052] {3*x-2+2.06*sqrt(1-2*x)};
\addplot[stream,one arrow=0.267,domain=0.4695529:0.4504052] {3*x-2+2.06*sqrt(1-2*x)};
\addplot[stream,one arrow=0.646,domain=0:0.1514612] {3*x-2+2.08*sqrt(1-2*x)};
\addplot[stream,one arrow=0.646,domain=0.3477832:0.4521249] {3*x-2+2.08*sqrt(1-2*x)};
\addplot[stream,one arrow=0.650,domain=0.4704515:0.4521249] {3*x-2+2.08*sqrt(1-2*x)};
\addplot[stream,one arrow=0.416,domain=0:0.1204445] {3*x-2+2.1*sqrt(1-2*x)};
\addplot[stream,one arrow=0.416,domain=0.3602222:0.4537346] {3*x-2+2.1*sqrt(1-2*x)};
\addplot[stream,one arrow=0.414,domain=0.4713042:0.4537346] {3*x-2+2.1*sqrt(1-2*x)};
\addplot[stream,one arrow=0.787,domain=0:0.0919179] {3*x-2+2.12*sqrt(1-2*x)};
\addplot[stream,one arrow=0.787,domain=0.3699932:0.4552453] {3*x-2+2.12*sqrt(1-2*x)};
\addplot[stream,one arrow=0.797,domain=0.4721145:0.4552453] {3*x-2+2.12*sqrt(1-2*x)};
\addplot[stream,one arrow=0.558,domain=0:0.0649162] {3*x-2+2.14*sqrt(1-2*x)};
\addplot[stream,one arrow=0.558,domain=0.3780615:0.4566664] {3*x-2+2.14*sqrt(1-2*x)};
\addplot[stream,one arrow=0.560,domain=0.4728856:0.4566664] {3*x-2+2.14*sqrt(1-2*x)};
\addplot[stream,one arrow=0.329,domain=0:0.0389334] {3*x-2+2.16*sqrt(1-2*x)};
\addplot[stream,one arrow=0.329,domain=0.3849332:0.4580062] {3*x-2+2.16*sqrt(1-2*x)};
\addplot[stream,one arrow=0.323,domain=0.4736203:0.4580062] {3*x-2+2.16*sqrt(1-2*x)};
\addplot[stream,domain=0:0.0136664] {3*x-2+2.18*sqrt(1-2*x)};
\addplot[stream,one arrow=0.700,domain=0.3909114:0.4592718] {3*x-2+2.18*sqrt(1-2*x)};
\addplot[stream,one arrow=0.706,domain=0.4743212:0.4592718] {3*x-2+2.18*sqrt(1-2*x)};
\addplot[stream,domain=0.4051837:0.4626829] {3*x-2+2.24*sqrt(1-2*x)};
\addplot[stream,domain=0.4762427:0.4626829] {3*x-2+2.24*sqrt(1-2*x)};
\addplot[stream,one arrow=0.241,domain=0.4189211:0.4665029] {3*x-2+2.32*sqrt(1-2*x)};
\addplot[stream,one arrow=0.233,domain=0.4784493:0.4665029] {3*x-2+2.32*sqrt(1-2*x)};
\addplot[stream,domain=0.4312812:0.4704016] {3*x-2+2.42*sqrt(1-2*x)};
\addplot[stream,domain=0.4807595:0.4704016] {3*x-2+2.42*sqrt(1-2*x)};
\addplot[stream,one arrow=0.383,domain=0.4435122:0.474695] {3*x-2+2.56*sqrt(1-2*x)};
\addplot[stream,one arrow=0.379,domain=0.4833687:0.474695] {3*x-2+2.56*sqrt(1-2*x)};
\addplot[stream,domain=0.4548376:0.4790558] {3*x-2+2.75*sqrt(1-2*x)};
\addplot[stream,domain=0.4860864:0.4790558] {3*x-2+2.75*sqrt(1-2*x)};
\addplot[stream,one arrow=0.525,domain=0.4662687:0.4838287] {3*x-2+3.05*sqrt(1-2*x)};
\addplot[stream,one arrow=0.525,domain=0.4891355:0.4838287] {3*x-2+3.05*sqrt(1-2*x)};
\addplot[stream,domain=0.4778686:0.4890454] {3*x-2+3.6*sqrt(1-2*x)};
\addplot[stream,domain=0.4925532:0.4890454] {3*x-2+3.6*sqrt(1-2*x)};
\addplot[black!48,line width=.46pt,no markers] coordinates {
(0.00000000,0.00000000) (0.00440044,0.00438099) (0.00880088,0.00872274) (0.01320132,0.01302471)
(0.01760176,0.01728636) (0.02200220,0.02150715) (0.02640264,0.02568650) (0.03080308,0.02982385)
(0.03520352,0.03391859) (0.03960396,0.03797011) (0.04400440,0.04197781) (0.04840484,0.04594103)
(0.05280528,0.04985914) (0.05720572,0.05373146) (0.06160616,0.05755731) (0.06600660,0.06133598)
(0.07040704,0.06506677) (0.07480748,0.06874892) (0.07920792,0.07238168) (0.08360836,0.07596429)
(0.08800880,0.07949593) (0.09240924,0.08297579) (0.09680968,0.08640303) (0.10121012,0.08977678)
(0.10561056,0.09309617) (0.11001100,0.09636026) (0.11441144,0.09956814) (0.11881188,0.10271883)
(0.12321232,0.10581133) (0.12761276,0.10884463) (0.13201320,0.11181768) (0.13641364,0.11472938)
(0.14081408,0.11757862) (0.14521452,0.12036426) (0.14961496,0.12308510) (0.15401540,0.12573992)
(0.15841584,0.12832746) (0.16281628,0.13084641) (0.16721672,0.13329542) (0.17161716,0.13567310)
(0.17601760,0.13797802) (0.18041804,0.14020868) (0.18481848,0.14236355) (0.18921892,0.14444103)
(0.19361936,0.14643948) (0.19801980,0.14835718) (0.20242024,0.15019237) (0.20682068,0.15194321)
(0.21122112,0.15360778) (0.21562156,0.15518412) (0.22002200,0.15667016) (0.22442244,0.15806376)
(0.22882288,0.15936272) (0.23322332,0.16056470) (0.23762376,0.16166730) (0.24202420,0.16266802)
(0.24642464,0.16356423) (0.25082508,0.16435320) (0.25522552,0.16503207) (0.25962596,0.16559787)
(0.26402640,0.16604747) (0.26842684,0.16637761) (0.27282728,0.16658486) (0.27722772,0.16666565)
(0.28162816,0.16661619) (0.28602860,0.16643254) (0.29042904,0.16611054) (0.29482948,0.16564579)
(0.29922992,0.16503369) (0.30363036,0.16426936) (0.30803080,0.16334766) (0.31243124,0.16226314)
(0.31683168,0.16101004) (0.32123212,0.15958224) (0.32563256,0.15797326) (0.33003300,0.15617618)
(0.33443344,0.15418367) (0.33883388,0.15198786) (0.34323432,0.14958038) (0.34763476,0.14695225)
(0.35203520,0.14409383) (0.35643564,0.14099478) (0.36083608,0.13764394) (0.36523652,0.13402928)
(0.36963696,0.13013775) (0.37403740,0.12595521) (0.37843784,0.12146628) (0.38283828,0.11665416)
(0.38723872,0.11150047) (0.39163916,0.10598499) (0.39603960,0.10008546) (0.40044004,0.09377722)
(0.40484048,0.08703284) (0.40924092,0.07982171) (0.41364136,0.07210944) (0.41804180,0.06385720)
(0.42244224,0.05502087) (0.42684268,0.04554996) (0.43124312,0.03538631) (0.43564356,0.02446222)
(0.44004400,0.01269823) (0.44444444,0.00000000)};
\addplot[black!48,line width=.46pt,no markers] coordinates {
(0.18734896,0.00000000) (0.18956485,0.00154292) (0.19178074,0.00306759) (0.19399663,0.00457381)
(0.19621252,0.00606138) (0.19842842,0.00753009) (0.20064431,0.00897975) (0.20286020,0.01041013)
(0.20507609,0.01182101) (0.20729198,0.01321219) (0.20950788,0.01458344) (0.21172377,0.01593452)
(0.21393966,0.01726520) (0.21615555,0.01857525) (0.21837144,0.01986443) (0.22058734,0.02113248)
(0.22280323,0.02237916) (0.22501912,0.02360421) (0.22723501,0.02480736) (0.22945090,0.02598836)
(0.23166680,0.02714692) (0.23388269,0.02828277) (0.23609858,0.02939562) (0.23831447,0.03048519)
(0.24053036,0.03155117) (0.24274626,0.03259327) (0.24496215,0.03361118) (0.24717804,0.03460457)
(0.24939393,0.03557313) (0.25160983,0.03651653) (0.25382572,0.03743442) (0.25604161,0.03832647)
(0.25825750,0.03919232) (0.26047339,0.04003161) (0.26268929,0.04084397) (0.26490518,0.04162902)
(0.26712107,0.04238637) (0.26933696,0.04311564) (0.27155285,0.04381641) (0.27376875,0.04448826)
(0.27598464,0.04513078) (0.27820053,0.04574353) (0.28041642,0.04632605) (0.28263231,0.04687789)
(0.28484821,0.04739857) (0.28706410,0.04788763) (0.28927999,0.04834456) (0.29149588,0.04876885)
(0.29371177,0.04915998) (0.29592767,0.04951741) (0.29814356,0.04984061) (0.30035945,0.05012899)
(0.30257534,0.05038198) (0.30479123,0.05059898) (0.30700713,0.05077938) (0.30922302,0.05092254)
(0.31143891,0.05102782) (0.31365480,0.05109454) (0.31587070,0.05112202) (0.31808659,0.05110954)
(0.32030248,0.05105637) (0.32251837,0.05096175) (0.32473426,0.05082492) (0.32695016,0.05064505)
(0.32916605,0.05042134) (0.33138194,0.05015291) (0.33359783,0.04983889) (0.33581372,0.04947835)
(0.33802962,0.04907037) (0.34024551,0.04861395) (0.34246140,0.04810809) (0.34467729,0.04755174)
(0.34689318,0.04694382) (0.34910908,0.04628320) (0.35132497,0.04556872) (0.35354086,0.04479917)
(0.35575675,0.04397329) (0.35797264,0.04308978) (0.36018854,0.04214729) (0.36240443,0.04114441)
(0.36462032,0.04007967) (0.36683621,0.03895155) (0.36905210,0.03775846) (0.37126800,0.03649875)
(0.37348389,0.03517068) (0.37569978,0.03377245) (0.37791567,0.03230219) (0.38013157,0.03075791)
(0.38234746,0.02913755) (0.38456335,0.02743896) (0.38677924,0.02565987) (0.38899513,0.02379791)
(0.39121103,0.02185058) (0.39342692,0.01981526) (0.39564281,0.01768920) (0.39785870,0.01546947)
(0.40007459,0.01315303) (0.40229049,0.01073664) (0.40450638,0.00821686) (0.40672227,0.00559010)
(0.40893816,0.00285250) (0.41115405,0.00000000)};
\addplot[black!45,line width=.46pt,densely dotted] coordinates {(.444444,-.083)(.444444,.191)};
\addplot[black!72,line width=.6pt] coordinates {(-.018,0)(.507,0)};
\addplot[black,line width=.72pt,densely dotted] coordinates {(.2696667,.191)(.361,-.083)};
\addplot[orbit,draw=trackouter,line width=1.16pt,two arrows={.25}{.73}] coordinates {
(0.00000000,0.00000000) (0.01052053,0.01040850) (0.02079405,0.02035177) (0.03116589,0.03016157)
(0.04121250,0.03943754) (0.05059637,0.04789398) (0.06048207,0.05657860) (0.07045726,0.06510103)
(0.08006975,0.07307683) (0.08946729,0.08064183) (0.09860293,0.08776813) (0.10842475,0.09517016)
(0.11747559,0.10174452) (0.12631990,0.10793200) (0.13400224,0.11311004) (0.14197404,0.11828350)
(0.15188533,0.12442180) (0.15995722,0.12917128) (0.16825045,0.13380849) (0.17674982,0.13829634)
(0.18573008,0.14273536) (0.19429647,0.14666781) (0.20330398,0.15047079) (0.21243838,0.15396404)
(0.21858684,0.15610065) (0.22787955,0.15898752) (0.23411039,0.16068317) (0.24036080,0.16218259)
(0.24907357,0.16392196) (0.25602110,0.16500335) (0.26401230,0.16589548) (0.27163193,0.16637879)
(0.27783509,0.16649473) (0.28473006,0.16631756) (0.29131868,0.16583331) (0.29809805,0.16499801)
(0.30455710,0.16386841) (0.31118375,0.16235366) (0.31747906,0.16056353) (0.32368264,0.15844710)
(0.32978758,0.15600460) (0.33578749,0.15323755) (0.34167650,0.15014868) (0.34744926,0.14674194)
(0.35331584,0.14287318) (0.35883728,0.13883540) (0.36441044,0.13434601) (0.36968892,0.12968720)
(0.37500257,0.12457246) (0.38016805,0.11916552) (0.38518354,0.11347843) (0.39022496,0.10729851)
(0.39510280,0.10084613) (0.39981671,0.09413704) (0.40452634,0.08693511) (0.40906094,0.07949400)
(0.41342157,0.07183292) (0.41789207,0.06342260) (0.42216713,0.05480835) (0.42637677,0.04572990)
(0.43038059,0.03649287) (0.43463576,0.02595736) (0.43860837,0.01534502) (0.44209233,0.00516784)
(0.44306124,0.00193233) (0.44334785,0.00044335)};
\addplot[orbit,draw=black!88,line width=.79pt,one arrow=.884] coordinates {
(0.44334785,0.00044335) (0.44315625,0.00005210) (0.44226453,0.00000014) (0.19073459,0.00000017)
(0.18939818,0.00002550) (0.18908775,0.00018909)};
\addplot[orbit,draw=trackclay,line width=1.16pt,two arrows={.24}{.786}] coordinates {
(0.18908775,0.00018909) (0.18984624,0.00103642) (0.19224253,0.00287575) (0.20153962,0.00927550)
(0.21120020,0.01542792) (0.22093850,0.02119981) (0.22979297,0.02607253) (0.23842808,0.03046918)
(0.24695780,0.03445344) (0.25535665,0.03801223) (0.26330851,0.04103237) (0.27123745,0.04368877)
(0.27898065,0.04592339) (0.28666948,0.04777233) (0.29414575,0.04919770) (0.30154137,0.05022653)
(0.30884328,0.05084949) (0.31590179,0.05105939) (0.32284875,0.05086737) (0.32964911,0.05027363)
(0.33631762,0.04927781) (0.34284565,0.04788160) (0.34922532,0.04608869) (0.35556321,0.04386069)
(0.36173292,0.04123513) (0.36772821,0.03822215) (0.37375131,0.03470385) (0.37967493,0.03072669)
(0.38541722,0.02634222) (0.39096347,0.02156962) (0.39673536,0.01598394) (0.40225158,0.00997117)
(0.40495102,0.00673517) (0.40728956,0.00369904) (0.40874226,0.00154878) (0.40921610,0.00040922)};
\addplot[orbit,draw=black!88,line width=.79pt,one arrow=.817] coordinates {
(0.40921610,0.00040922) (0.40913373,0.00018262) (0.40886270,0.00005891) (0.40720301,0.00000035)
(0.24549083,0.00000063) (0.24363963,0.00003779) (0.24328407,0.00010869) (0.24316709,0.00024317)};
\addplot[orbit,draw=tracksea,line width=1.16pt,one arrow=.245] coordinates {
(0.24316709,0.00024317) (0.24351812,0.00067546) (0.24461705,0.00142936) (0.24913273,0.00396304)
(0.25514616,0.00698434) (0.26154100,0.00992920) (0.26725037,0.01234808) (0.27298404,0.01458024)
(0.27872072,0.01661325) (0.28435020,0.01840851) (0.28967256,0.01991828) (0.29487218,0.02121129)
(0.30003759,0.02231151) (0.30506992,0.02320029) (0.31005811,0.02389626) (0.31499722,0.02439687)
(0.31988262,0.02470019) (0.32470995,0.02480487) (0.32940576,0.02471299) (0.33411696,0.02442068)
(0.33875794,0.02392826) (0.34332502,0.02323672) (0.34781461,0.02234772) (0.35222313,0.02126351)
(0.35654689,0.01998703) (0.36078198,0.01852198) (0.36522141,0.01674596) (0.36954690,0.01476524)
(0.37377487,0.01257479) (0.37788137,0.01018790) (0.38222816,0.00735244) (0.38621782,0.00441234)
(0.38926496,0.00179711) (0.39004195,0.00094450) (0.39030949,0.00039031)};
\addplot[orbit,draw=black!88,line width=.79pt] coordinates {
(0.39030949,0.00039031) (0.39017575,0.00016963) (0.38976489,0.00005600) (0.38742025,0.00000054)
(0.27143469,0.00000146) (0.26922198,0.00005012) (0.26878601,0.00013469) (0.26866239,0.00026866)};
\addplot[orbit,draw=trackheath,line width=1.16pt,one arrow=.245] coordinates {
(0.26866239,0.00026866) (0.26888121,0.00055445) (0.26953084,0.00097502) (0.27216656,0.00226781)
(0.27613096,0.00394376) (0.28068201,0.00568016) (0.28492618,0.00715647) (0.28921377,0.00851731)
(0.29351860,0.00975371) (0.29775401,0.01084245) (0.30555839,0.01250937) (0.30939882,0.01316332)
(0.31321567,0.01370085) (0.31700525,0.01412060) (0.32076425,0.01442153) (0.32448963,0.01460289)
(0.32811182,0.01466418) (0.33171986,0.01460886) (0.33527024,0.01443734) (0.33881738,0.01414607)
(0.34231817,0.01373701) (0.34576993,0.01321113) (0.34916978,0.01256977) (0.35251452,0.01181464)
(0.35585952,0.01093117) (0.35937003,0.00985963) (0.36279652,0.00866356) (0.36612684,0.00734960)
(0.36939348,0.00590316) (0.37274628,0.00423303) (0.37570508,0.00255296) (0.37771548,0.00118073)
(0.37821665,0.00071058) (0.37838435,0.00037838)};
\addplot[orbit,draw=black!88,line width=.79pt] coordinates {
(0.37838435,0.00037838) (0.37822521,0.00017464) (0.37770232,0.00006015) (0.37465925,0.00000076)
(0.28665324,0.00000270) (0.28418769,0.00005852) (0.28368432,0.00014558) (0.28353521,0.00028354)};
\addplot[orbit,draw=trackstraw,line width=1.08pt] coordinates {
(0.28353521,0.00028354) (0.28410437,0.00075537) (0.28588418,0.00155308) (0.28865917,0.00258205)
(0.29201687,0.00368731) (0.29870679,0.00558303) (0.30549392,0.00714146) (0.31168672,0.00824976)
(0.31779015,0.00904247) (0.32382970,0.00952289) (0.32978262,0.00968686) (0.33556538,0.00953671)
(0.34127724,0.00907230) (0.34689514,0.00829026) (0.35234029,0.00720301) (0.35803123,0.00568974)
(0.36344657,0.00384245) (0.36606629,0.00277180) (0.36827586,0.00173018) (0.36968961,0.00090217)
(0.37016343,0.00037016)};
\addplot[orbit,draw=black!88,line width=.79pt] coordinates {
(0.37016343,0.00037016) (0.36995213,0.00016794) (0.36930511,0.00006010) (0.36560105,0.00000102)
(0.29672051,0.00000440) (0.29402689,0.00006794) (0.29349498,0.00015156) (0.29331442,0.00029331)};
\addplot[orbit,draw=trackslate,line width=1.01pt] coordinates {
(0.29331442,0.00029331) (0.29373506,0.00064492) (0.29499203,0.00117336) (0.29957397,0.00260212)
(0.30495626,0.00394115) (0.31055566,0.00505883) (0.31566599,0.00584896) (0.32072842,0.00641486)
(0.32575675,0.00675812) (0.33072764,0.00687552) (0.33557000,0.00676877) (0.34036121,0.00643804)
(0.34503583,0.00588768) (0.34960641,0.00511783) (0.35444375,0.00403063) (0.35891918,0.00273462)
(0.36271902,0.00130449) (0.36378243,0.00074587) (0.36413516,0.00036414)};
\addplot[orbit,draw=black!88,line width=.79pt,-stealth] coordinates {
(0.36413516,0.00036414) (0.36394351,0.00018694) (0.36333897,0.00007958) (0.36028040,0.00000465)
(0.30508781,0.00000279) (0.30197709,0.00003097) (0.30062871,0.00012302)};
\addplot[stable] coordinates {
(0.27783509,0.16649473) (0.31631358,0.05105925) (0.32506510,0.02480470) (0.32844534,0.01466399)
(0.33010445,0.00968666) (0.33104156,0.00687532)};
\addplot[unstable] coordinates {
(0.33333333,0.00000000) (0.33333333,0.00000000) (0.33333333,0.00000000) (0.33333333,0.00000000)
(0.33333333,0.00000000) (0.33333333,0.00000000)};
\node[anchor=north,fill=white,inner sep=.7pt,font=\small] at (axis cs:.18735,-.0046) {$\nu_-$};
\node[anchor=north,fill=white,inner sep=.7pt,font=\small] at (axis cs:.41115,-.0046) {$\nu_+$};
\draw[thin,black!80,preaction={draw=white,line width=1.3pt}] (axis cs:.196,-.052) -- (axis cs:.323,-.005);
\node[anchor=east,fill=white,inner sep=1.6pt,font=\small] at (axis cs:.199,-.052) {Null cluster};
\end{axis}
\begin{axis}[shellaxes,name=radial,at={(flow.south east)},anchor=south west,xshift=.096\textwidth,
  xmin=-.275,xmax=2.635,ymin=-.025,ymax=.974,
  xlabel={$z-z_\ast=\ln(r/r_\ast)$},ylabel={$2m(r)/r$},
  xtick={0,1,2},ytick={0,.333333,.666667,.888889},
  yticklabels={$0$,$\frac13$,$\frac23$,$\frac89$}]
\addplot[draw=none,fill=black!5] coordinates {(-.275,.6666667)(3.4,.6666667)(3.4,.8888889)(-.275,.8888889)} \closedcycle;
\addplot[black!59,thin,dashed] coordinates {(-.275,.6666667)(3.4,.6666667)};
\addplot[black!59,thin,dashed] coordinates {(-.275,.8888889)(3.4,.8888889)};
\addplot[orbit,draw=trackouter,line width=1.16pt] coordinates {
(-0.25000000,0.00000000) (-0.02218215,0.00000000)};
\addplot[orbit,draw=trackouter,line width=1.16pt] coordinates {
(-0.02218215,0.00000000) (-0.00889532,0.00011631) (-0.00718763,0.00064035) (-0.00610817,0.00188140)
(-0.00427959,0.01163299) (-0.00313669,0.03598486) (-0.00123434,0.21684949) (0.00104136,0.82831182)
(0.00167958,0.87679196) (0.00292640,0.88669570)};
\addplot[orbit,draw=black!88,line width=.79pt,one arrow=.59] coordinates {
(0.00292640,0.88669570) (0.05473903,0.84221261) (0.10005839,0.80489603) (0.14789750,0.76729705)
(0.19640499,0.73096569) (0.24620150,0.69545757) (0.29697159,0.66103046) (0.34847506,0.62784697)
(0.40110778,0.59565624) (0.45468489,0.56458256) (0.50978327,0.53431644) (0.56596608,0.50512475)
(0.62278448,0.47722450) (0.68198043,0.44979462) (0.74265360,0.42331556) (0.81097092,0.39536152)
(0.85083828,0.37991798) (0.85685280,0.37817550)};
\addplot[orbit,draw=trackclay,line width=1.16pt,one arrow=.32] coordinates {
(0.85685280,0.37817550) (0.85828314,0.37855997) (0.85941801,0.37988966) (0.86108558,0.38624076)
(0.86331881,0.42123130) (0.86818357,0.77612342) (0.86945401,0.81036120) (0.87032567,0.81662093)
(0.87167903,0.81843220)};
\addplot[orbit,draw=black!88,line width=.79pt,one arrow=.67] coordinates {
(0.87167903,0.81843220) (0.87419708,0.81699713) (0.94175134,0.76365532) (0.99986516,0.72054129)
(1.06258053,0.67674013) (1.12656342,0.63479649) (1.19431273,0.59321396) (1.26384497,0.55336781)
(1.30282633,0.53221181) (1.34239405,0.51156457) (1.38727389,0.48913080) (1.39204049,0.48699720)
(1.39487842,0.48633418)};
\addplot[orbit,draw=tracksea,line width=1.16pt,one arrow=.31] coordinates {
(1.39487842,0.48633418) (1.39635403,0.48669958) (1.39749545,0.48778888) (1.39926511,0.49246135)
(1.40186295,0.51628155) (1.40391884,0.56908137) (1.40825773,0.74875715) (1.41007529,0.77414824)
(1.41127656,0.77911655) (1.41300083,0.78061898)};
\addplot[orbit,draw=black!88,line width=.79pt] coordinates {
(1.41300083,0.78061898) (1.41668288,0.77869156) (1.46612756,0.74118290) (1.51489399,0.70590523)
(1.55960232,0.67504048) (1.60494597,0.64511527) (1.65590060,0.61306709) (1.70797486,0.58195908)
(1.77527708,0.54408384) (1.78578023,0.53860517) (1.79017367,0.53732477)};
\addplot[orbit,draw=trackheath,line width=1.16pt] coordinates {
(1.79017367,0.53732477) (1.79162126,0.53761465) (1.79281175,0.53848674) (1.79475655,0.54222602)
(1.79769113,0.56012397) (1.80011289,0.59832827) (1.80555288,0.73115833) (1.80785233,0.75132456)
(1.80933599,0.75548912) (1.81133961,0.75676870)};
\addplot[orbit,draw=black!88,line width=.79pt] coordinates {
(1.81133961,0.75676870) (1.81334771,0.75616302) (1.81646543,0.75417727) (1.86035647,0.72187400)
(1.90215063,0.69232566) (1.97027044,0.64673501) (2.01358957,0.61931716) (2.05741791,0.59275975)
(2.09569315,0.57058244) (2.10120894,0.56787805) (2.10465341,0.56707042)};
\addplot[orbit,draw=trackstraw,line width=1.08pt] coordinates {
(2.10465341,0.56707042) (2.10733845,0.56804267) (2.10943663,0.57117319) (2.11268028,0.58552469)
(2.11542954,0.61500739) (2.12191487,0.71905578) (2.12463677,0.73562499) (2.12636083,0.73920920)
(2.12859319,0.74032685)};
\addplot[orbit,draw=black!88,line width=.79pt] coordinates {
(2.12859319,0.74032685) (2.13097778,0.73966820) (2.13463485,0.73746716) (2.20317046,0.68875657)
(2.26998687,0.64424010) (2.30905125,0.61955849) (2.34815446,0.59581123) (2.36119473,0.58846159)
(2.36465138,0.58705464) (2.36716584,0.58662883)};
\addplot[orbit,draw=trackslate,line width=1.01pt] coordinates {
(2.36716584,0.58662883) (2.36991227,0.58747011) (2.37211472,0.59011242) (2.37564011,0.60196165)
(2.37870596,0.62571027) (2.38618373,0.71017627) (2.38930063,0.72417864) (2.39121370,0.72727410)
(2.39364539,0.72827033)};
\addplot[orbit,draw=black!88,line width=.79pt] coordinates {
(2.39364539,0.72827033) (2.39670042,0.72742595) (2.40141673,0.72461328) (2.46011517,0.68347511)
(2.51512950,0.64688979) (2.57027167,0.61219840) (2.58337319,0.60443861) (2.59000000,0.60125742)};
\addplot[stable] coordinates {
(0.00000000,0.55567018) (0.86641185,0.63262716) (1.40574619,0.65013020) (1.80234990,0.65689067)
(2.11805806,0.66020889) (2.38171423,0.66208312)};
\addplot[unstable] coordinates {
(0.28848134,0.66666667) (1.07757770,0.66666667) (1.57208481,0.66666667) (1.93991691,0.66666667)
(2.23576819,0.66666667) (2.48501526,0.66666667)};
\draw[black!85,thin,->] (axis cs:.276,.810) -- (axis cs:.021,.878);
\node[anchor=west,inner sep=.8pt,font=\small] at (axis cs:.288,.802) {$\Gamma$};
\draw[trackouter,line width=1.18pt] (axis cs:0.5510,.309) -- (axis cs:0.6360,.309);
\draw[trackclay,line width=1.18pt] (axis cs:0.6360,.309) -- (axis cs:0.7210,.309);
\draw[tracksea,line width=1.18pt] (axis cs:0.7210,.309) -- (axis cs:0.8060,.309);
\addplot[stable] coordinates {(.68,.195)};
\addplot[unstable] coordinates {(.68,.081)};
\node[anchor=west,font=\small] at (axis cs:.79,.309) {$p/\rho=10^{-3}$};
\node[anchor=west,font=\small] at (axis cs:.79,.195) {Stable light ring};
\node[anchor=west,font=\small] at (axis cs:.79,.081) {Unstable light ring};
\end{axis}
\end{tikzpicture}
\setlength{\captionindent}{24pt}
\caption{The grey streamlines show the traceless thin-shell limit. A single thin shell with flat interior attains $\Gamma=8/9$ (cf.\ Wheeler's spherical geon~\cite[p.~525]{Wheeler:1955zz} and the photon shells in~\cite{Andreasson:2015agw}). Among admissible traceless shells, only the null cluster at $(1/3,0)$ attains $\Gamma=2/3$ (Figure~\ref{fig:hbh}). Each coloured arc gives the matching rise of $2m/r$ along one solution of infinite mass (Section~\ref{sec:spiral}). Its crossings of $Q=1-3\nu$ mark alternating stable and unstable light rings, starting at $r_\ast$ ($z_\ast=\ln r_\ast$).}\label{fig:portrait}
\end{figure}

In Figure~\ref{fig:portrait}, $\nu$ reverses direction at each peak and trough of $2m/r$, while $z$ increases throughout. For shells of arbitrary thickness with $\rho\ge0$ and $T\ge\alpha\rho$, \eqref{eq:dQ} gives
\[
 \frac{dQ}{dz}+BQ
 \ge q\,\frac{(3+2\alpha)(\nu_\alpha-\nu)}{1-2\nu}.
\]
The coefficient of $q$ is the slope of the limiting arc at $Q=0$. The proof of Theorem~\ref{thm:main} uses this inequality directly for shells of arbitrary thickness and requires no convergence of solutions to the limiting curves.

\endgroup
\enlargethispage{14pt}
\section{The lower bound}\label{sec:main}

We formulate the hypotheses so as to include both the Einstein--Vlasov shells of Proposition~\ref{prop:A21} and the null cluster, whose density is discontinuous at the edges.

\begin{definition}\label{def:adm}
Let $0\le R_0<R_1<\infty$ and $M_0\ge0$, with $R_0>2M_0$ if $R_0>0$ and $M_0=0$ if $R_0=0$. A triple $(\rho,p,p_T)$ of functions on $[R_0,R_1]$ is an \emph{admissible shell} if
\begin{enumerate}
\item[(H0)] $[R_0,R_1]$ is the smallest closed interval outside which $\rho$ vanishes a.e. In particular, $\rho$ is nonzero on a set of positive measure in every one-sided neighbourhood of either edge within the shell.
\item[(H1)] $\rho$ and $p_T$ are bounded and measurable, and $\rho\ge0$ a.e.
\item[(H2)] $p$ is absolutely continuous on $[R_0,R_1]$ if $R_0>0$ and locally absolutely continuous on $(0,R_1]$ if $R_0=0$. We require $p(R_1)=0$ and, at the inner edge, $p(R_0)=0$ if $R_0>0$ or $r^2p(r)\to0$ as $r\to0$ if $R_0=0$.
\item[(H3)] $2m(r)<r$ for $r\in[R_0,R_1]$ with $r>0$, where $m$ is given by \eqref{eq:lambda}.
\item[(H4)] the TOV equation \eqref{eq:TOV} holds a.e.\ on $[R_0,R_1]$ with $\mu'$ given by \eqref{eq:mu'}.
\end{enumerate}
We set $\nu(0)=0$ at a regular centre. Statements that $p$ vanishes identically refer to positive radii, since (H2) leaves $p(0)$ unspecified. The shell is \emph{traceless} if in addition $\rho=p+2p_T$ a.e. In Theorem~\ref{thm:main} we also allow $R_1=\infty$, writing $[R_0,R_1]$ for $[R_0,\infty)$ in this case. In (H0) require the same minimal interval with unbounded essential support. Apply (H1)--(H4) on every finite truncation, retaining the inner conditions and imposing no pressure condition at the truncation radius. Replace $p(R_1)=0$ by $\liminf_{r\to\infty}r^3p(r)\le0$ and require $m\to M<\infty$, $\mu,\lambda\to0$ at infinity. Elsewhere admissible shells have finite outer radius unless specified.
\end{definition}

The Einstein--Vlasov shells of Proposition~\ref{prop:A21} are admissible traceless shells with $\rho,p,p_T$ continuous and $p>0$ on $(R_0,R_1)$. The null cluster on $[3M_0,3M]$, $M_0>0$, is an admissible traceless shell with $p\equiv0$.

Restricting the supremum in \eqref{eq:Gamma} to the essential support of $\rho$ does not change its value. Indeed, $m$ is constant on each gap in the support, so $m/r$ is non-increasing across the gap.

\begin{theorem}[Sharp lower compactness bound and rigidity]\label{thm:main}
Let an admissible shell satisfy $T\ge\alpha\rho$ a.e.\ for some constant $\alpha>-1$, and let $\nu_\alpha=(1+\alpha)/(3+2\alpha)$. Then
\begin{equation}\label{eq:main}
\Gamma=\sup_{\substack{R_0\le r\le R_1\\ r>0}}\frac{2m(r)}{r}\;\ge\;\frac{2(1+\alpha)}{3+2\alpha} .
\end{equation}
The inequality is strict if $R_1=\infty$. For $R_1<\infty$ the bound is sharp and rigid, with equality if and only if $m(r)=\nu_\alpha r$ and $p\equiv0$. For $-1<\alpha<0$ the equality cases are self-similar Einstein clusters with constant circular speed (Section~\ref{sec:HBH}).

In particular, if $T\ge0$, then $\Gamma\ge2/3$, with equality if and only if the shell is the null cluster. In this case the entire shell is an extended photon sphere, with $h'\equiv0$ on $[3M_0,3M]$.
\end{theorem}

Theorem~\ref{thm:main} extends Hod's lower bound~\cite[Eq.~(25)]{Hod:2014ena} to $\alpha>-1$ without assuming the dominant energy condition. It also allows a central black hole and establishes sharpness and rigidity for finite shells. See Section~\ref{sec:hod} for a comparison.

\begingroup
\setlength{\abovedisplayskip}{5pt plus 2pt minus 2pt}
\setlength{\belowdisplayskip}{5pt plus 2pt minus 2pt}
\enlargethispage{14pt}
\begin{proof}
If $\nu>\nu_\alpha$ anywhere in the shell, the strict inequality follows immediately. Suppose $\nu\le\nu_\alpha$ on $[R_0,R_1]$. Then $1-2\nu\ge1-2\nu_\alpha=\frac{1}{3+2\alpha}>0$. Let $z=\ln r$. By (H4), \eqref{eq:dQ} gives
\begin{equation}\label{eq:AB}
\frac{dQ}{dz}=A-BQ,\qquad A\equiv\frac{q(3+2\alpha)(\nu_\alpha-\nu)}{1-2\nu}+4\pi r^2(T-\alpha\rho)\ge0 .
\end{equation}
By (H1) and the assumptions $\nu\le\nu_\alpha$ and $T\ge\alpha\rho$, both terms in $A$ are non-negative. By \eqref{eq:lambda} and \eqref{eq:mu'}, $r\mu'=(\nu+Q)/(1-2\nu)$ and $r\lambda'=(q-\nu)/(1-2\nu)$, so that
\[
1+r(2\mu'+\lambda')=B+\frac{Q}{1-2\nu}.
\]
By (H2), \eqref{eq:lambda} and \eqref{eq:mu'}, $re^{2\mu+\lambda}Q$ is locally absolutely continuous for $r>0$. Differentiating and using \eqref{eq:AB}, we obtain a.e.
\begin{equation}\label{eq:weighted}
\frac{d}{dr}\big(re^{2\mu+\lambda}Q\big)
=e^{2\mu+\lambda}\left(A+\frac{Q^2}{1-2\nu}\right)\ge0 .
\end{equation}
Since $A\ge0$, \eqref{eq:weighted} shows that $re^{2\mu+\lambda}Q$ is non-decreasing, and $Q(r)\to0$ as $r\downarrow R_0$ by (H2). If $R_0=0$, then $\nu=O(r^2)$ by (H1), so $\lambda\to0$ and $r\mu'\to0$. Integrating $|r\mu'|\le1/4$ near zero gives $e^{2\mu}=O(r^{-1/2})$. Thus $re^{2\mu+\lambda}Q\to0$ as $r\downarrow R_0$ in either case, whence
\begin{equation}\label{eq:nonnegative}
re^{2\mu+\lambda}Q\ge0\qquad\text{for all }r\in(R_0,R_1).
\end{equation}
If $R_1<\infty$, then $Q(R_1)=0$ by (H2). If $R_1=\infty$, asymptotic flatness and the outer condition give $\liminf_{r\to\infty}re^{2\mu+\lambda}Q\le0$. In either case, monotonicity and \eqref{eq:nonnegative} imply $Q\equiv0$. By \eqref{eq:weighted} the non-negative terms on the right vanish separately. Thus
\begin{equation}\label{eq:A0}
Q\equiv0,\qquad q(\nu_\alpha-\nu)=0,\qquad T=\alpha\rho\quad\text{a.e.}
\end{equation}
For unbounded support, $m(r)\to M<\infty$ implies $\nu(r)\to0$. Since $\nu_\alpha>0$, \eqref{eq:A0} forces $\rho=0$ a.e.\ beyond a finite radius, contradicting (H0). Thus the bound is strict in that case.

For $R_1<\infty$ it remains to show that \eqref{eq:A0} forces $m(r)=\nu_\alpha r$ for every $r\in[R_0,R_1]$. By (H0) and (H1), $m(r)>0$ for every $r>R_0$ in the shell. Let $(a,b)$ be a connected component of the open set
\[
U=\{r\in(R_0,R_1):\ \nu(r)<\nu_\alpha\}.
\]
On $(a,b)$, \eqref{eq:A0} gives $q=0$ a.e., so $m$ is constant and $\nu=m/r$ is strictly decreasing. If $b<R_1$, continuity would give both $\nu(b)=\nu_\alpha$ and $\nu(b)\le\nu(r)<\nu_\alpha$ for $a<r<b$. If $b=R_1$, then $\rho=0$ a.e.\ on $(a,R_1)$, contrary to (H0). Thus $U$ is empty and $\nu\equiv\nu_\alpha$ on $[R_0,R_1]$ by continuity.

It follows from \eqref{eq:dnu} and \eqref{eq:A0} that
\[
\rho=\frac{\nu_\alpha}{4\pi r^2},\qquad p\equiv0,\qquad 2p_T=(1+\alpha)\rho\quad\text{a.e.}
\]
Since $\nu(0)=0<\nu_\alpha$ at a regular centre, equality requires $R_0>0$. Hence $\nu(R_0)=M_0/R_0=\nu_\alpha$ gives $R_0=M_0/\nu_\alpha$.

Conversely, the self-similar shell on $[M_0/\nu_\alpha,R_1]$ with $M_0>0$, $M_0/\nu_\alpha<R_1<\infty$, $\rho=\nu_\alpha/(4\pi r^2)$, $p\equiv0$ and $2p_T=(1+\alpha)\rho$ satisfies (H0)--(H4) with $\nu\equiv\nu_\alpha$, so equality is attained. If $\nu\not\equiv\nu_\alpha$ or $p\not\equiv0$, the assumption $\nu\le\nu_\alpha$ fails and $\Gamma>2\nu_\alpha$.

For $-1<\alpha<0$, the circular speed in the equality case is constant, with $r\mu'=\nu_\alpha/(1-2\nu_\alpha)=1+\alpha$ by \eqref{eq:mu'}. This yields the Einstein clusters of Section~\ref{sec:HBH}. If $T\ge0$, taking $\alpha=0$ in \eqref{eq:main} gives $\Gamma\ge2/3$, with equality if and only if the shell is the null cluster. Then \eqref{eq:NC} gives $h\equiv1/(27M^2)$ on $[3M_0,3M]$.
\end{proof}
\endgroup

\begin{remark}\label{rem:mechanism}
At equality in \eqref{eq:main}, $r\mu'=1+\alpha$ by \eqref{eq:mu'}. Both the circular speed and $\Gamma$ tend to zero as $\alpha\downarrow-1$. For $\alpha>0$ the circular geodesics are spacelike.

For $R_1=\infty$ the outer condition on $p$ follows from $|p|\le C\rho$ a.e.\ for large $r$. Indeed, $\liminf_{r\to\infty}r^3|p(r)|=0$ since $\int^\infty r^2\rho\,dr<\infty$. Since $\nu\to0$, we have $\nu<\nu_\alpha$ for large $r$, so \eqref{eq:weighted} makes $e^{2\mu+\lambda}r^3p$ non-decreasing there. It has a subsequence tending to zero, hence $r^3p\to0$ by asymptotic flatness. If $p$ is also non-negative for large $r$, it must vanish on this interval, and \eqref{eq:AB} then gives $\rho=0$ a.e.\ there. Thus massless Vlasov matter, for which $0\le p\le\rho$ and $T=0$, must have bounded support under these assumptions.

Even $r^\beta p\to0$ for every $\beta<3$ does not suffice in general. For $\alpha>-1$ and $0<\eps<1$, let
\[
m(r)=\frac{\eps r^3}{(1+r^2)^{3/2}},\qquad
4\pi\rho=\frac{3\eps}{(1+r^2)^{5/2}},\qquad
4\pi p=\frac{(1+\alpha)\eps}{(1+r^2)^{3/2}}.
\]
Determine $\mu$ by \eqref{eq:mu'} with $\mu(\infty)=0$ and $p_T$ by \eqref{eq:TOV}. Since $Q=(1+\alpha)\nu$, we have $\mu'=(2+\alpha)\nu/[r(1-2\nu)]$. The centre is regular and the metric is asymptotically flat with total mass $\eps$. Equations \eqref{eq:dnu} and \eqref{eq:dQ} give
\[
4\pi r^2(T-\alpha\rho)=\frac{(2+\alpha)\nu(q+Q)}{1-2\nu}\ge0 .
\]
Here $r^3p\to(1+\alpha)\eps/(4\pi)>0$, while $\Gamma=4\eps/(3\sqrt3)$ can be arbitrarily small for fixed $\alpha$.
\end{remark}

\subsection{Complementary bounds}\label{sec:upper}

For shells with $p\equiv0$, equation \eqref{eq:cluster} gives an upper bound if the tangential stress is bounded relative to the density.

\begin{proposition}\label{prop:upper}
Let $(\rho,p,p_T)$ be an admissible shell on $[R_0,R_1]$ with $p\equiv0$, and suppose that $2p_T\le\kappa\,\rho$ a.e.\ for some constant $\kappa>0$. Then
\begin{equation}\label{eq:upperprop}
\frac{2m(r)}{r}\;\le\;\frac{2\kappa}{1+2\kappa}\qquad\text{for all }r\in[R_0,R_1],\ r>0 .
\end{equation}
In particular, if $p\equiv0$ and $2p_T\le\rho$ then $\Gamma\le2/3$, and $R_0\ge3M_0$.
\end{proposition}

\begin{proof}
By \eqref{eq:cluster}, $\rho\nu=2p_T(1-2\nu)\le\kappa\rho(1-2\nu)$ a.e. Hence $\nu\le\kappa/(1+2\kappa)$ a.e.\ on $\{\rho>0\}$. Every neighbourhood of a point in the essential support of $\rho$ meets this set in positive measure, so continuity extends the bound to the whole support. On each intervening gap $m$ is constant and $m/r$ is non-increasing. This proves \eqref{eq:upperprop}, including at the edges.
\end{proof}

For earlier results on vanishing radial stress see \cite{Bondi92,Bondi99,Florides}. For an Einstein cluster, $2p_T=v^2\rho\le\rho$, so $r\ge3m(r)$. If the cluster is traceless, the upper and lower bounds coincide and Theorem~\ref{thm:main} identifies the null cluster. The upper bound $2/3$ alone is also attained with a regular centre. Take $m(r)=r^3/(3a^2)$ for $0\le r\le a$ and $m(r)=r/3$ for $a\le r\le b$, where $0<a<b$, with $p=0$ and $p_T$ given by \eqref{eq:cluster}.

For comparison, without a trace condition we obtain a pointwise alternative.

\begin{theorem}\label{thm:general}
Let $(\rho,p,p_T)$ be an admissible shell satisfying $\rho+p\ge0$ a.e.\ Then either
\begin{equation}\label{eq:general}
\frac{m(r)}{r}\,\big(\rho(r)+4p_T(r)\big)\;>\;2p_T(r)
\end{equation}
on a set of positive measure, or $p\equiv0$ and $2p_T\,(1-2\nu)=\rho\,\nu$ a.e., as in \eqref{eq:cluster}. Where $\rho+4p_T>0$, \eqref{eq:general} reads $2m/r>4p_T/(\rho+4p_T)$.
\end{theorem}

\begin{proof}
By \eqref{eq:dQgen}, $dQ/dz=\tilde A-\tilde BQ$ with
\[
\tilde A=\frac{8\pi r^2p_T\,(1-2\nu)-q\nu}{1-2\nu},\qquad \tilde B=\frac{q+Q+\nu}{1-2\nu}.
\]
Continuity of $\nu$ on the compact interval and (H3) give $1-2\nu\ge c>0$. The radial null energy condition gives $q+Q\ge0$, so $\tilde B$ is bounded and nonnegative. If \eqref{eq:general} holds on no set of positive measure then $\tilde A\ge0$ a.e. With $z_1=\ln R_1$ and $\tilde I(z)=\exp(\int_{z_1}^z\tilde B(s)\,ds)$ we have $0<\tilde I\le1$ and $d(\tilde I Q)/dz=\tilde I\tilde A\ge0$. Both boundary limits are zero by (H2), so $Q\equiv0$ and $\tilde A=0$ a.e., giving \eqref{eq:cluster}.
\end{proof}

\begin{remark}[Two-sided compactness bounds]\label{rem:twosided}
Let a finite admissible shell satisfy $p\ge0$ and $\alpha\rho\le T\le\beta\rho$ a.e., where $-1<\alpha\le\beta$. Combining Theorem~\ref{thm:main} with the upper bound in~\cite[Theorem~1]{Andreasson:2007ck} (cf.\ \cite[Sec.~2, after (2.10)]{Andreasson:2021lsh} for a central black hole) gives
\[
 \frac{2(1+\alpha)}{3+2\alpha}\ \le\ \Gamma\ \le\ 1-\frac{1}{(3+2\beta)^2}.
\]
\end{remark}

\goodbreak
\section{Consequences for Einstein--Vlasov shells}\label{sec:cons}

\subsection{The strict lower bound}

\begin{corollary}\label{cor:vlasov}
Every nontrivial admissible finite shell generated by a nonnegative massless Vlasov distribution function, with a regular centre or a Schwarzschild black hole inside, satisfies
\[
\Gamma>\frac23 .
\]
Here $f$ is an ordinary function of $(r,w,L)$ with the moments \eqref{eq:matter}. In particular the result applies to the shells of Proposition~\ref{prop:A21} and to nontrivial regular static solutions of the massless Einstein--Vlasov system with compact support.
\end{corollary}

\begin{proof}
By \eqref{eq:traceless}, $T=0$. Theorem~\ref{thm:main} with $\alpha=0$ gives $\Gamma\ge2/3$, with equality only if $p\equiv0$. Since the integrand defining $p$ in \eqref{eq:matter} is nonnegative, $f$ would vanish almost everywhere off $w=0$. This set of exceptional momenta has measure zero, so $\rho=0$ a.e., contrary to (H0). The measure-valued solution in Proposition~\ref{prop:nc} illustrates why the distinction is needed.
\end{proof}

\begin{remark}\label{rem:vlasov-bounds}
The supremum in \eqref{eq:Gamma} is taken over positive radii in the shell interval $[R_0,R_1]$. If $M_0>0$, the supremum over all $r>2M_0$ would equal $1$, since $2m(r)/r=2M_0/r\to1$ as $r\downarrow2M_0$. Combining Corollary~\ref{cor:vlasov} with the known upper bound \cite{Andreasson:2007ck,Andreasson:2021lsh,Andreasson:2015agw}, we obtain
\[
 \frac23<\Gamma<\frac89 .
\]
\end{remark}

\subsection{The edges of the shell}

For a traceless shell other than the null cluster, Theorem~\ref{thm:main} gives $2m/r>2/3$ somewhere in the shell. When the radial pressure is non-negative, the TOV equation near each edge gives the following bounds on the two radii.

\begin{lemma}[Edge lemma]\label{lem:edge}
Let $(\rho,p,p_T)$ be an admissible traceless shell on $[R_0,R_1]$ with $p\ge0$. Then
\begin{enumerate}
\item[(i)] $2M_0/R_0\le2/3$ if $R_0>0$. When $M_0>0$, the inner edge therefore lies at or outside the photon sphere of the black hole.
\item[(ii)] $2M/R_1\ge2/3$, i.e.\ the outer edge lies at or inside the photon sphere of the total mass $M=m(R_1)$.
\end{enumerate}
\end{lemma}

\begin{proof}
Near either positive edge let $I(z)=\exp(\int_{z_*}^z B(s)\,ds)$, where $z_*$ is the logarithm of that edge radius. Since $B$ is locally bounded up to the edge, $I$ is positive and finite there. With $T=0$, \eqref{eq:dQ} gives
\[
 \frac{d(IQ)}{dz}=Iq\,\frac{1-3\nu}{1-2\nu}.
\]
If $\nu(R_0)>1/3$ at a positive inner edge, then $IQ$ is non-increasing just to its right. If $\nu(R_1)<1/3$, then $IQ$ is non-decreasing just to the left of the outer edge. In either case $IQ\ge0$ and its value at the edge is zero, so it vanishes throughout the corresponding interval. Since $1-3\nu$ has strict sign there, $q=0$ a.e.\ on that interval, contradicting (H0).
\end{proof}

\subsection{Photon spheres of the shells}

\begin{corollary}\label{cor:photon}
Let $(\rho,p,p_T)$ be an admissible traceless shell around a Schwarzschild black hole of mass $M_0$, with $p\ge0$ and $\rho,p$ continuous, and suppose $R_0>3M_0$. Then
\[
\frac{2M_0}{R_0}<\frac23\le\frac{2M}{R_1},
\]
and the inner vacuum region contains an unstable photon sphere at $r=3M_0$. Two further photon spheres exist.
\begin{enumerate}
\item[(a)] The function $h=e^{2\mu}/r^2$ has a local minimum at some $r_a\in(R_0,R_1)$. Nearby null geodesics with $E^2/\ell^2$ slightly above $h(r_a)$ are trapped in the matter.
\item[(b)] The photon sphere at $r=3M\ge R_1$ admits arbitrarily small outward perturbations escaping to infinity. For $3M>R_1$ it is a strict local maximum of $h$.
\end{enumerate}
For the Einstein--Vlasov shells of Proposition~\ref{prop:A21} the minimum in (a) is nondegenerate.
\end{corollary}

\begin{proof}
The inequalities follow from $R_0>3M_0$ and Lemma~\ref{lem:edge}(ii). Since $m$ and $p$ are continuous, $\mu$ is $C^1$ by \eqref{eq:mu'} and so is $h$, with $h'=-hN/(r-2m)$ by \eqref{eq:h'} and $N=2(1-3\nu-Q)$.

(a) At $R_0$, $Q=0$ and $\nu=M_0/R_0<1/3$, so $N(R_0)>0$ and $h'(R_0)<0$. Since $R_0>3M_0$ the shell is not the null cluster, so by Theorem~\ref{thm:main} there is $r_*\in(R_0,R_1]$ with $\nu(r_*)>1/3$. Since $Q\ge0$, $N(r_*)<0$ and $h'(r_*)>0$. Hence the minimum of $h$ over $[R_0,r_*]$ is attained at an interior point $r_a$ with $N(r_a)=0$. Since $h(r_a)<\min\{h(R_0),h(r_*)\}$, null geodesics starting near $r_a$ with $E^2/\ell^2$ slightly above $h(r_a)$ remain in $(R_0,r_*)$. To show that the trapped geodesics stay in the matter even when the shell has gaps, observe that $\rho$ and $p$ are continuous. Equations \eqref{eq:dnu} and \eqref{eq:dQ} therefore give $\nu,Q\in C^1$ in the interior, and \eqref{eq:h'} gives $h\in C^2$. At any critical point of $h$ one has $N=0$ and $dQ/dz=-2Q$. Thus
\[
 rN'=2(1-3q+Q),\qquad h''=\frac{2h(3q-Q-1)}{r(r-2m)}.
\]
Every minimiser on $[R_0,r_*]$ therefore satisfies $q\ge(1+Q)/3>0$. By compactness, for sufficiently small $\delta>0$ the sublevel set $\{r\in[R_0,r_*]:h(r)\le h(r_a)+\delta\}$ lies in $\{\rho>0\}$. This proves (a).

For the shells of Proposition~\ref{prop:A21}, the substitution $s=rw$ in \eqref{eq:matter} gives $q=r^{-2}F_0(h)$ and $Q=r^{-2}F_1(h)$, with $F_0,F_1$ smooth in the interior of the occupied layer by \cite[Lemma~3.3]{Andreasson:2021lsh}. Write $U=N/2$ and use a dot for $d/dz$. Equations \eqref{eq:dnu} and \eqref{eq:dQ} give
\[
 \dot U=1-3q+Q-\left(1+\frac{q+Q}{1-2\nu}\right)U .
\]
If $h''(r_a)=0$, then $U=\dot U=0$ there. Since $\dot h=0$, we have $\dot q=-2q$ and $\dot Q=-2Q$, so $\ddot U=6q-2Q=2$. Hence $U>0$ on both sides of $r_a$ sufficiently close to it, and \eqref{eq:h'} gives $h'<0$ on both sides. This contradicts minimality.

(b) For $r\ge R_1$, $h=(1-2M/r)/r^2$, whose maximum on $[R_1,\infty)$ is at $r=3M$, since $3M\ge R_1$. If $3M>R_1$ this is the usual unstable photon sphere of the exterior Schwarzschild region. If $3M=R_1$ then $N(R_1)=2(1-3\nu(R_1))=0$, so $R_1$ is a critical point of $h$, and $h$ decreases for $r>R_1$. Thus an arbitrarily small outward perturbation of the circular orbit can escape to infinity.

In the inner vacuum region $h=C(1-2M_0/r)/r^2$ with $C>0$ has its maximum at $3M_0<R_0$.
\end{proof}

Numerical examples and an argument for photon spheres within the matter are given in~\cite[Sec.~5.3 and Remark~5.1]{Andreasson:2021lsh}. Further photon spheres may occur. For light-ring pairs in horizonless systems see \cite{Cunha:2017qtt}. For stable trapping and wave decay see \cite{Cardoso:2014sna,Keir:2014oka}.

\enlargethispage{16pt}
\subsection{Relation to earlier results}\label{sec:hod}

Hod \cite{Hod:2007dm} obtained $\Gamma>2/3$ for globally regular Einstein--Yang--Mills solitons under the energy and decay assumptions stated there. For regular horizonless configurations satisfying the dominant energy condition and $T\ge\alpha\rho\ge0$, he obtained $\Gamma\ge 2(1+\alpha)/(3+2\alpha)$ and established the existence of at least two photon spheres~\cite[Eq.~(25) and Sec.~V]{Hod:2014ena}. His argument for the bound uses a change of sign of $r^2p$ \cite[Eqs.~(19)--(22)]{Hod:2014ena}. For massless Vlasov matter $p\ge0$, and both $p$ and $\rho$ may vanish at a shell edge. The monotonicity formula \eqref{eq:weighted} requires neither a sign change nor division by $\rho$.

For a regular centre or hollow interior, Bondi \cite{Bondi99} derived the surface bound $2M/R_1\ge2\Omega/(1+2\Omega)$ for non-negative pressures and $p+2p_T=\Omega\rho$ with constant $0<\Omega\le1$. For $\Omega=1$ this is Lemma~\ref{lem:edge}(ii), whose proof also covers a central black hole and vanishing edge density. Theorem~\ref{thm:main} bounds the supremum under a one-sided trace condition, allows negative radial pressure and characterises equality.

\section{Thin shells and the phase plane}\label{sec:thin}

\subsection{The junction condition}\label{sec:junction}

Consider a static shell of radius $R>2m_+$ separating Schwarzschild masses $0\le m_-<m_+$. Write $\sigma$ and $\varpi$ for the surface density and pressure. For $2\varpi=(1+\alpha)\sigma$, $\alpha>-1$, the Israel junction conditions~\cite{Frauendiener:1990nao,Israel:1966rt} give
\begin{equation}\label{eq:thin}
 \left(1-\frac{2m_-}{R}\right)\left(1-\frac{2m_+}{R}\right)
   =\frac{1}{(3+2\alpha)^2}.
\end{equation}
Since $0\le m_-<m_+$, \eqref{eq:thin} gives the thin-shell bounds~\cite[Eqs.~(5.41)--(5.43)]{Riojas:2026god}
\[
 \frac{2m_-}{R}<2\nu_\alpha<\frac{2m_+}{R}\le1-\frac{1}{(3+2\alpha)^2}.
\]
The upper bound coincides with the sharp bound in~\cite[Theorem~1]{Andreasson:2007ck} for $\Omega=1+\alpha$. Equality holds precisely for $m_-=0$, as in~\cite[Theorem~2]{Andreasson:2007ck}. The lower endpoint is approached as $(m_+-m_-)/R\to0$. For $-1<\alpha\le0$, the self-similar Einstein clusters arising as continuum limits of nested shells attain $\Gamma=2\nu_\alpha$~\cite[Eq.~(5.49) and Sec.~5.5.2]{Riojas:2026god}. Compare Theorem~\ref{thm:main} and Remark~\ref{rem:twosided} with $\beta=\alpha$.

For $\alpha=0$, $3m_-<R<3m_+$ and $2/3<2m_+/R\le8/9$ (cf.\ Lemma~\ref{lem:edge}). Among traceless shells of finite thickness, only the null cluster attains $\Gamma=2/3$ by Theorem~\ref{thm:main}.

For nested shells of radii $R_i$ with the same $\alpha$, let $\nu_{i,\pm}=m(R_i^\pm)/R_i$. By \eqref{eq:thin} the largest $\nu_{i,+}$ is paired with the smallest $\nu_{i,-}$. If $\Gamma/2=\max_i\nu_{i,+}\to\nu_\alpha$, then $\min_i\nu_{i,-}\to\nu_\alpha$ as well. Since $m/r$ decreases in the vacuum gaps, the convergence of $m/r$ to $\nu_\alpha$ is uniform across the layers and gaps.

\subsection{Convergence to the fixed point}\label{sec:spiral}

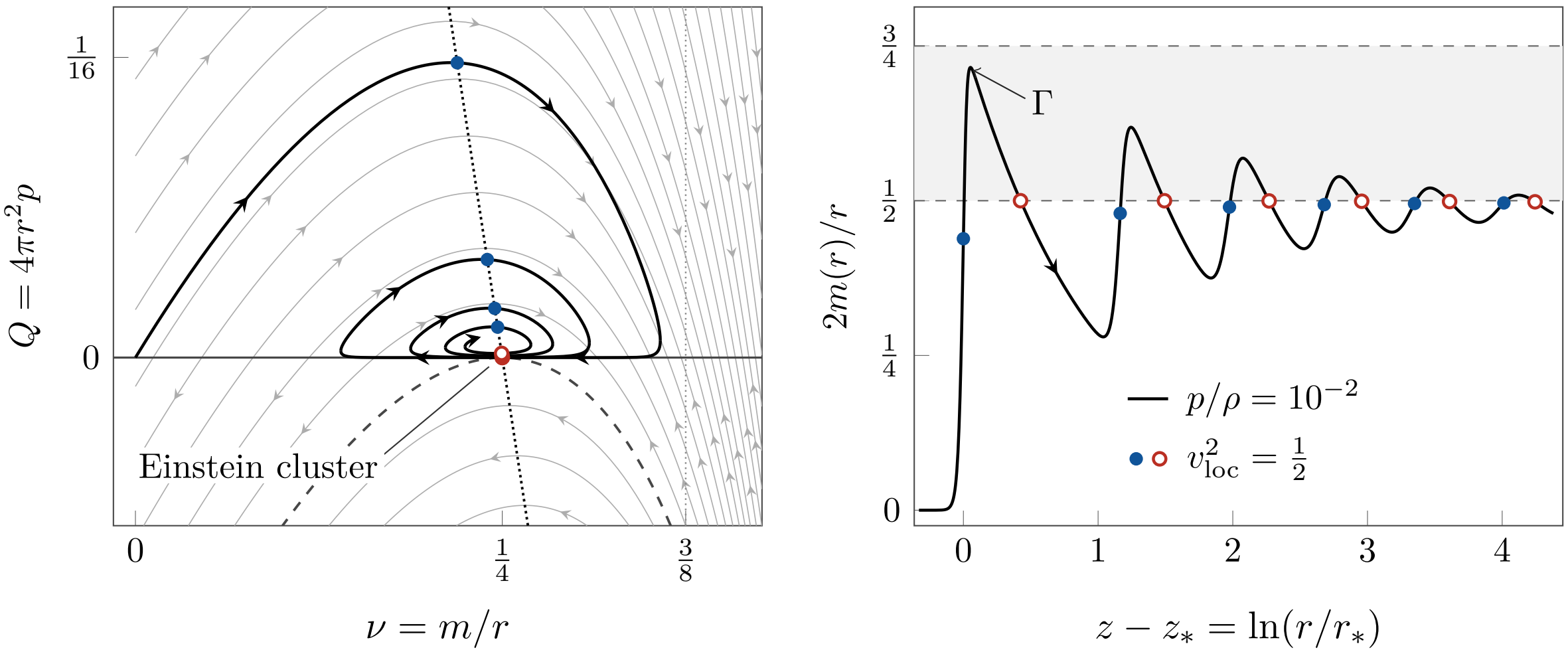
\begin{figure}[!htbp]
\centering
\begin{tikzpicture}[
  one arrow/.style={postaction={decorate},decoration={markings,mark=at position #1 with {\arrow{stealth}}}},
  two arrows/.style 2 args={postaction={decorate},decoration={markings,
      mark=at position #1 with {\arrow{stealth}},mark=at position #2 with {\arrow{stealth}}}}]
\definecolor{upcross}{RGB}{16,84,153}
\definecolor{downcross}{RGB}{186,47,35}
\pgfplotsset{
  shellaxes/.style={width=.409\textwidth,height=.327\textwidth,scale only axis,
    tick pos=left, tick label style={font=\small}, label style={font=\small},
    tick style={black!65}, axis line style={black!70},clip=true,
    every axis x label/.style={at={(axis description cs:.5,-.135)},anchor=north},
    ylabel style={yshift=-1pt}},
  stream/.style={black!32,line width=.31pt,samples=55},
  orbit/.style={black,line width=.85pt,line join=round,no markers},
  filledorbit/.style={only marks,mark=*,mark size=1.64pt,mark options={draw=upcross,fill=upcross,line width=.52pt}},
  openorbit/.style={only marks,mark=*,mark size=1.77pt,mark options={draw=downcross,fill=white,line width=.85pt}}
}
\begin{axis}[shellaxes,name=flow,xmin=-.015,xmax=.427,ymin=-.035,ymax=.073,
  xlabel={$\nu=m/r$},ylabel={$Q=4\pi r^2 p$},
  xtick={0,.25,.375},xticklabels={$0$,$\frac14$,$\frac38$},
  scaled y ticks=false,ytick={0,.0625},yticklabels={$0$,$\frac{1}{16}$}]
\addplot[stream,one arrow=0.220,domain=0.3078:0.21875] {2*x-1.5+1.37*sqrt(1-2*x)};
\addplot[stream,one arrow=0.566,domain=0.3364934:0.1693941] {2*x-1.5+1.385*sqrt(1-2*x)};
\addplot[stream,one arrow=0.352,domain=0.3531797:0.1318203] {2*x-1.5+1.4*sqrt(1-2*x)};
\addplot[black!72,dashed,line width=.72pt,samples=105,domain=0.3647876:0.1002124] {2*x-1.5+sqrt(2)*sqrt(1-2*x)};
\addplot[stream,one arrow=0.484,domain=0.1630221:0.06755] {2*x-1.5+1.43*sqrt(1-2*x)};
\addplot[stream,two arrows={.25}{.74},domain=0.1630221:0.3145279] {2*x-1.5+1.43*sqrt(1-2*x)};
\addplot[stream,one arrow=0.484,domain=0.375:0.3145279] {2*x-1.5+1.43*sqrt(1-2*x)};
\addplot[stream,one arrow=0.270,domain=0.1182705:0.0360568] {2*x-1.5+1.446*sqrt(1-2*x)};
\addplot[stream,two arrows={.25}{.74},domain=0.1182705:0.3362715] {2*x-1.5+1.446*sqrt(1-2*x)};
\addplot[stream,one arrow=0.270,domain=0.3834852:0.3362715] {2*x-1.5+1.446*sqrt(1-2*x)};
\addplot[stream,one arrow=0.617,domain=0.0801356:0.0056194] {2*x-1.5+1.462*sqrt(1-2*x)};
\addplot[stream,two arrows={.25}{.74},domain=0.0801356:0.3511424] {2*x-1.5+1.462*sqrt(1-2*x)};
\addplot[stream,one arrow=0.617,domain=0.3906586:0.3511424] {2*x-1.5+1.462*sqrt(1-2*x)};
\addplot[stream,one arrow=0.403,domain=0.0451728:0] {2*x-1.5+1.478*sqrt(1-2*x)};
\addplot[stream,two arrows={.25}{.74},domain=0.0451728:0.3625852] {2*x-1.5+1.478*sqrt(1-2*x)};
\addplot[stream,one arrow=0.403,domain=0.3968591:0.3625852] {2*x-1.5+1.478*sqrt(1-2*x)};
\addplot[stream,domain=0.0120756:0] {2*x-1.5+1.494*sqrt(1-2*x)};
\addplot[stream,two arrows={.25}{.74},domain=0.0120756:0.3719064] {2*x-1.5+1.494*sqrt(1-2*x)};
\addplot[stream,one arrow=0.749,domain=0.4023064:0.3719064] {2*x-1.5+1.494*sqrt(1-2*x)};
\addplot[stream,one arrow=0.535,domain=0:0.3797649] {2*x-1.5+1.51*sqrt(1-2*x)};
\addplot[stream,one arrow=0.535,domain=0.4071521:0.3797649] {2*x-1.5+1.51*sqrt(1-2*x)};
\addplot[stream,one arrow=0.321,domain=0:0.13127] {2*x-1.5+1.526*sqrt(1-2*x)};
\addplot[stream,one arrow=0.321,domain=0.277392:0.386546] {2*x-1.5+1.526*sqrt(1-2*x)};
\addplot[stream,one arrow=0.321,domain=0.4115056:0.386546] {2*x-1.5+1.526*sqrt(1-2*x)};
\addplot[stream,one arrow=0.667,domain=0:0.0791634] {2*x-1.5+1.542*sqrt(1-2*x)};
\addplot[stream,one arrow=0.667,domain=0.3049546:0.392497] {2*x-1.5+1.542*sqrt(1-2*x)};
\addplot[stream,one arrow=0.667,domain=0.4154487:0.392497] {2*x-1.5+1.542*sqrt(1-2*x)};
\addplot[stream,one arrow=0.453,domain=0:0.0363548] {2*x-1.5+1.558*sqrt(1-2*x)};
\addplot[stream,one arrow=0.453,domain=0.3229632:0.3977872] {2*x-1.5+1.558*sqrt(1-2*x)};
\addplot[stream,one arrow=0.453,domain=0.4190443:0.3977872] {2*x-1.5+1.558*sqrt(1-2*x)};
\addplot[stream,one arrow=0.239,domain=0.3395577:0.4036527] {2*x-1.5+1.578*sqrt(1-2*x)};
\addplot[stream,one arrow=0.239,domain=0.4231245:0.4036527] {2*x-1.5+1.578*sqrt(1-2*x)};
\addplot[stream,one arrow=0.585,domain=0.3524322:0.4088453] {2*x-1.5+1.598*sqrt(1-2*x)};
\addplot[stream,one arrow=0.585,domain=0.4268142:0.4088453] {2*x-1.5+1.598*sqrt(1-2*x)};
\addplot[stream,one arrow=0.371,domain=0.3634252:0.4137085] {2*x-1.5+1.619*sqrt(1-2*x)};
\addplot[stream,one arrow=0.371,domain=0.427:0.4137085] {2*x-1.5+1.619*sqrt(1-2*x)};
\addplot[stream,one arrow=0.718,domain=0.3726277:0.4180728] {2*x-1.5+1.64*sqrt(1-2*x)};
\addplot[stream,one arrow=0.718,domain=0.427:0.4180728] {2*x-1.5+1.64*sqrt(1-2*x)};
\addplot[stream,one arrow=0.504,domain=0.3815559:0.4225527] {2*x-1.5+1.664*sqrt(1-2*x)};
\addplot[stream,domain=0.427:0.4225527] {2*x-1.5+1.664*sqrt(1-2*x)};
\addplot[stream,one arrow=0.290,domain=0.3903839:0.427] {2*x-1.5+1.692*sqrt(1-2*x)};
\addplot[stream,one arrow=0.636,domain=0.3986679:0.427] {2*x-1.5+1.723*sqrt(1-2*x)};
\addplot[stream,one arrow=0.422,domain=0.4059755:0.427] {2*x-1.5+1.755*sqrt(1-2*x)};
\addplot[stream,one arrow=0.768,domain=0.4130372:0.427] {2*x-1.5+1.791*sqrt(1-2*x)};
\addplot[stream,one arrow=0.554,domain=0.4197669:0.427] {2*x-1.5+1.831*sqrt(1-2*x)};
\addplot[black!45,line width=.46pt,densely dotted] coordinates {(.375,-.035)(.375,.073)};
\addplot[black!72,line width=.6pt] coordinates {(-.015,0)(.427,0)};
\addplot[black,line width=.72pt,densely dotted] coordinates {(.2135,.073)(.2675,-.035)};
\addplot[orbit,two arrows={.24}{.69}] coordinates {
(0,0) (0.0075186,0.0037157) (0.0149716,0.0073117) (0.0223167,0.0107685) (0.0296932,0.014151)
(0.0369412,0.0173857) (0.0442396,0.0205516) (0.0514413,0.0235836) (0.0585654,0.026491) (0.065563,0.0292555)
(0.0727377,0.0319936) (0.0796964,0.0345538) (0.0865774,0.0369908) (0.0932722,0.039269) (0.1000207,0.0414706)
(0.1067713,0.043575) (0.113472,0.0455647) (0.1200711,0.047425) (0.1265186,0.0491449) (0.1331898,0.0508203)
(0.1396407,0.0523367) (0.1458262,0.0536924) (0.1521627,0.0549786) (0.1553847,0.055592) (0.1586409,0.0561834)
(0.164774,0.0572182) (0.1681199,0.0577384) (0.1710105,0.0581621) (0.1744077,0.0586291) (0.1773395,0.0590048)
(0.1802886,0.059357) (0.1832536,0.0596845) (0.1862332,0.0599864) (0.1892262,0.0602619) (0.192231,0.0605099)
(0.1952463,0.0607298) (0.1982707,0.0609205) (0.2007967,0.0610566) (0.2038336,0.0611919) (0.206875,0.0612959)
(0.2099194,0.061368) (0.2124575,0.0614032) (0.215503,0.061415) (0.2185467,0.0613933) (0.2215868,0.0613374)
(0.2241163,0.0612645) (0.2271453,0.0611451) (0.2301658,0.0609906) (0.2331758,0.0608009) (0.235675,0.0606158)
(0.2386613,0.0603611) (0.2411381,0.0601219) (0.243603,0.0598581) (0.2465439,0.0595093) (0.2489792,0.0591919)
(0.2518814,0.0587794) (0.2547601,0.0583326) (0.2576135,0.0578521) (0.2599708,0.0574263) (0.2627734,0.0568856)
(0.265546,0.0563131) (0.268287,0.0557096) (0.2705458,0.0551837) (0.2732248,0.054526) (0.2758678,0.0538401)
(0.2784736,0.0531273) (0.2810408,0.0523887) (0.283568,0.0516256) (0.2860542,0.0508394) (0.2884982,0.0500315)
(0.2932552,0.0483565) (0.2955665,0.0474923) (0.2982047,0.0464645) (0.3007793,0.0454178) (0.303289,0.044355)
(0.3057331,0.0432784) (0.3084452,0.0420347) (0.3132942,0.0396767) (0.3181248,0.0371477) (0.3228713,0.0344757)
(0.3274692,0.0316967) (0.3320754,0.0287075) (0.3363655,0.025718) (0.3385774,0.0240907) (0.3407864,0.0224005)
(0.3447902,0.0191481) (0.3466985,0.0174969) (0.3485059,0.015859) (0.3501877,0.0142565) (0.3517231,0.0127098)
(0.3530957,0.0112369) (0.3542936,0.0098529) (0.3553095,0.0085692) (0.356173,0.0073439) (0.3568337,0.0062449)
(0.3573135,0.0052352) (0.3575929,0.0043576) (0.3576869,0.0035769)};
\addplot[orbit,two arrows={.29}{.77}] coordinates {
(0.3576869,0.0035769) (0.3576395,0.0030834) (0.3574896,0.0026224) (0.3572413,0.0022172) (0.3568848,0.0018519)
(0.3564348,0.0015387) (0.3558589,0.0012558) (0.3551737,0.0010141) (0.3543591,0.0008055) (0.3534405,0.000634)
(0.3523979,0.0004917) (0.3511809,0.0003717) (0.3497901,0.0002744) (0.3482006,0.0001971) (0.3463592,0.0001366)
(0.3415685,0.000056) (0.3324115,0.0000123) (0.3124513,0.0000009) (0.1740973,0.0000018) (0.1611393,0.0000114)
(0.1539306,0.0000377) (0.1499934,0.0000778) (0.1470299,0.000141) (0.1447367,0.0002341) (0.1429818,0.0003627)
(0.1422542,0.000445) (0.1416415,0.0005385) (0.1411268,0.0006456) (0.1407158,0.0007647) (0.1403956,0.0008994)
(0.1401673,0.00105) (0.1400311,0.0012169) (0.1399861,0.0013999)};
\addplot[orbit,one arrow=.28] coordinates {
(0.1399861,0.0013999) (0.1400406,0.0016217) (0.1402033,0.0018645) (0.1404772,0.0021323) (0.1408642,0.0024253)
(0.1419655,0.0030784) (0.1434976,0.0038208) (0.1454755,0.0046584) (0.1478756,0.0055778) (0.150608,0.006544)
(0.1536296,0.0075423) (0.1567901,0.0085254) (0.160095,0.0094975) (0.1635288,0.0104545) (0.1671011,0.0113976)
(0.1706657,0.0122888) (0.1743385,0.0131572) (0.1779767,0.0139689) (0.1816323,0.0147369) (0.1849179,0.0153869)
(0.1882343,0.0160044) (0.1915633,0.0165855) (0.1948866,0.0171266) (0.1981862,0.0176252) (0.2014452,0.0180795)
(0.204647,0.0184886) (0.2079202,0.0188683) (0.2111121,0.0192006) (0.2143574,0.0194996) (0.2176495,0.0197621)
(0.220829,0.0199762) (0.2240378,0.0201523) (0.2271147,0.0202827) (0.2303602,0.0203789) (0.2334583,0.0204303)
(0.2365565,0.0204414) (0.2396478,0.0204116) (0.2427251,0.0203404) (0.2456293,0.0202345) (0.2486592,0.020083)
(0.2516546,0.0198911) (0.2546086,0.0196598) (0.2575146,0.0193904) (0.2603665,0.0190846) (0.2632961,0.0187266)
(0.2661529,0.0183333) (0.2689309,0.0179076) (0.2717509,0.0174304) (0.274473,0.016925) (0.2772091,0.0163709)
(0.2798286,0.0157951) (0.2826448,0.015124) (0.2854029,0.0144114) (0.2880813,0.0136631) (0.2907446,0.0128595)
(0.2932736,0.0120359) (0.2957206,0.0111758) (0.2980471,0.0102917) (0.3002173,0.0093972) (0.3022463,0.0084847)
(0.3040841,0.0075733) (0.3056568,0.0067007) (0.3069763,0.0058622) (0.3080174,0.0050727) (0.3087644,0.004344)
(0.309211,0.0036839) (0.3093592,0.0030936)};
\addplot[orbit] coordinates {
(0.3093592,0.0030936) (0.3092796,0.0027037) (0.3090406,0.0023493) (0.3086376,0.0020266) (0.3080811,0.0017417)
(0.3073519,0.001484) (0.3064629,0.001258) (0.3053859,0.0010563) (0.3041381,0.000882) (0.3027056,0.0007314)
(0.3010721,0.0006017) (0.2991987,0.0004899) (0.2970661,0.0003949) (0.2918854,0.0002488) (0.2850409,0.0001499)
(0.2772934,0.0000948) (0.2669396,0.0000609) (0.2353051,0.0000472) (0.2146759,0.0000978) (0.2078525,0.0001477)
(0.2025166,0.0002191) (0.1986735,0.0003057) (0.195539,0.0004179) (0.1930053,0.00056) (0.1910052,0.0007358)
(0.1901804,0.0008386) (0.189475,0.0009513) (0.1888798,0.0010752) (0.1883951,0.0012106) (0.1880203,0.0013574)
(0.1877512,0.0015178) (0.1875913,0.0016895) (0.1875375,0.0018754)};
\addplot[orbit,one arrow=.31] coordinates {
(0.1875375,0.0018754) (0.1876299,0.0021393) (0.187905,0.0024244) (0.1883629,0.0027322) (0.1890011,0.0030609)
(0.1898147,0.0034084) (0.1908116,0.0037771) (0.1919713,0.0041589) (0.1932802,0.0045496) (0.1963056,0.0053463)
(0.199746,0.0061306) (0.2035134,0.0068825) (0.2075036,0.0075804) (0.211315,0.0081639) (0.2152513,0.0086882)
(0.2191784,0.0091355) (0.2231401,0.0095123) (0.2270782,0.0098135) (0.2310713,0.0100443) (0.2350107,0.0101978)
(0.2389888,0.0102766) (0.2428326,0.0102784) (0.2465742,0.0102079) (0.250312,0.0100637) (0.2540066,0.0098454)
(0.2576179,0.0095553) (0.2611057,0.0091984) (0.2645364,0.0087679) (0.2678485,0.0082698) (0.2711934,0.007673)
(0.2743167,0.0070143) (0.2771566,0.0063065) (0.2784454,0.00594) (0.2796377,0.0055674) (0.2807189,0.0051926)
(0.2816593,0.0048268) (0.2824855,0.0044593) (0.2831575,0.0041076) (0.2836856,0.0037677) (0.284065,0.0034424)
(0.284293,0.0031339) (0.284369,0.0028437)};
\addplot[orbit] coordinates {
(0.284369,0.0028437) (0.2842795,0.0025498) (0.2840103,0.0022778) (0.2835628,0.0020287) (0.282932,0.0018002)
(0.2821181,0.0015929) (0.2811242,0.0014069) (0.279942,0.0012399) (0.2785604,0.0010904) (0.2769819,0.0009584)
(0.2751954,0.0008422) (0.273172,0.0007399) (0.2708808,0.0006503) (0.265464,0.0005087) (0.2587876,0.0004131)
(0.2482913,0.0003564) (0.2373069,0.0003812) (0.2284332,0.0004792) (0.2248188,0.0005542) (0.2216991,0.0006477)
(0.2191722,0.000754) (0.2170195,0.0008798) (0.2152358,0.0010253) (0.2137864,0.0011932) (0.2126638,0.001385)
(0.2118631,0.0016022) (0.2115852,0.0017195) (0.2113851,0.0018441) (0.2112659,0.0019741) (0.2112254,0.0021123)};
\addplot[orbit] coordinates {
(0.2112254,0.0021123) (0.2112714,0.0022665) (0.211409,0.0024276) (0.2119584,0.0027694) (0.2128698,0.0031338)
(0.2141186,0.0035112) (0.2156733,0.0038925) (0.2175105,0.0042715) (0.2195694,0.004635) (0.2217947,0.0049739)
(0.2240764,0.005274) (0.2264281,0.0055402) (0.2288615,0.0057739) (0.2313409,0.0059715) (0.233831,0.0061305)
(0.2363657,0.0062531) (0.2388843,0.006336) (0.2413938,0.0063802) (0.2438354,0.0063859) (0.2462875,0.0063537)
(0.2486924,0.0062841) (0.2510591,0.006177) (0.2533922,0.0060317) (0.2556337,0.0058521) (0.2578115,0.0056361)
(0.2598664,0.0053897) (0.2618984,0.0050982) (0.2637588,0.0047793) (0.2654223,0.0044372) (0.2668444,0.0040808)
(0.2679874,0.0037198) (0.2688223,0.0033635) (0.2693302,0.0030205) (0.2694591,0.0028546) (0.2695019,0.002695)};
\addplot[orbit] coordinates {
(0.2695019,0.002695) (0.2694284,0.0024951) (0.2692098,0.0023075) (0.2688456,0.0021312) (0.2683311,0.0019654)
(0.2676726,0.0018124) (0.2668747,0.0016726) (0.2659237,0.0015433) (0.2648208,0.0014254) (0.2621609,0.0012235)
(0.2588713,0.0010649) (0.2549397,0.0009491) (0.2504235,0.0008781) (0.2449604,0.0008562) (0.239633,0.0008969)
(0.2349747,0.0009958) (0.2311555,0.0011485) (0.2296158,0.0012418) (0.228285,0.0013474) (0.2271575,0.0014657)
(0.2262358,0.0015964) (0.2255162,0.0017401) (0.2250013,0.0018961) (0.2246902,0.0020649) (0.2245858,0.0022459)};
\addplot[orbit,-stealth] coordinates {
(0.2245858,0.0022459) (0.2246367,0.0023785) (0.2247886,0.0025152) (0.2250419,0.0026562) (0.2253965,0.0028007)
(0.2263909,0.0030926) (0.2277306,0.0033798) (0.2293651,0.0036521) (0.2312477,0.0039014) (0.2333017,0.0041177)
(0.2354872,0.0042969)};
\addplot[filledorbit] coordinates {
(0.2193088,0.0613825) (0.2397954,0.0204091) (0.2448755,0.0102489) (0.2468293,0.0063414)};
\addplot[openorbit] coordinates {
(0.25,0) (0.2499783,0.0000434) (0.2498203,0.0003595) (0.2495648,0.0008704)};
\draw[thin,black!80,preaction={draw=white,line width=1.3pt}] (axis cs:.168,-.0205) -- (axis cs:.241,-.0019);
\node[anchor=east,fill=white,inner sep=1.6pt,font=\small] at (axis cs:.17,-.0225) {Einstein cluster};
\end{axis}
\begin{axis}[shellaxes,name=radial,at={(flow.south east)},anchor=south west,xshift=.096\textwidth,
  xmin=-.365,xmax=4.45,ymin=-.025,ymax=.813,
  xlabel={$z-z_\ast=\ln(r/r_\ast)$},ylabel={$2m(r)/r$},
  xtick={0,1,2,3,4},ytick={0,.25,.5,.75},yticklabels={$0$,$\frac14$,$\frac12$,$\frac34$}]
\addplot[draw=none,fill=black!5] coordinates {(-.365,.5)(4.45,.5)(4.45,.75)(-.365,.75)} \closedcycle;
\addplot[black!59,thin,dashed] coordinates {(-.365,.5)(4.45,.5)};
\addplot[black!59,thin,dashed] coordinates {(-.365,.75)(4.45,.75)};
\addplot[orbit,one arrow=0.3930597] coordinates {
(-0.33,0.0000001) (-0.203772,0.0000337) (-0.1606113,0.0002789) (-0.1445973,0.0006112) (-0.1318375,0.0011416)
(-0.1212185,0.0019197) (-0.1122267,0.00298) (-0.1025498,0.0047812) (-0.0942431,0.0071695) (-0.0868784,0.0102602)
(-0.0802844,0.0141301) (-0.0742898,0.0188827) (-0.0687235,0.0246885) (-0.0635853,0.03158) (-0.0588753,0.0395204)
(-0.0538227,0.0501772) (-0.0491127,0.0625481) (-0.0403778,0.0934233) (-0.0324136,0.1330982) (-0.0249633,0.1826376)
(-0.0187975,0.2338662) (-0.0124604,0.2961447) (0.0109184,0.5603789) (0.0163135,0.6093875) (0.0216229,0.6473359)
(0.0276175,0.6778595) (0.030786,0.6893106) (0.0342115,0.6986535) (0.0378082,0.7056533) (0.0417475,0.7107044)
(0.0461149,0.7138877) (0.0485127,0.7148115) (0.0509962,0.715286) (0.053394,0.715361) (0.0559631,0.7150998)
(0.0587891,0.7144825) (0.0617864,0.7135277) (0.0686373,0.7105203) (0.0772009,0.7057735) (0.092958,0.6957814)
(0.1608676,0.6506617) (0.2100229,0.6194692) (0.2677418,0.5847298) (0.326574,0.5513222) (0.379326,0.522993)
(0.4329344,0.4956947) (0.4875704,0.4693387) (0.5431484,0.4439658) (0.5764609,0.4294201) (0.6102016,0.4151733)
(0.6442849,0.4012619) (0.6787964,0.3876512) (0.7136504,0.3743748) (0.7489325,0.3614005) (0.7845573,0.348761)
(0.8203533,0.3365168) (0.8580333,0.3241207) (0.8945144,0.3126261) (0.9279982,0.3025966) (0.9570289,0.2944708)
(0.9802364,0.2885909) (0.9998471,0.284342) (1.0084964,0.2827861) (1.0165462,0.2815775) (1.0239965,0.280715)
(1.0310187,0.2801795) (1.0376984,0.2799741) (1.0440355,0.2801095) (1.0499444,0.2805811) (1.0555964,0.2814001)
(1.0609058,0.2825519) (1.066044,0.2840746) (1.0709253,0.2859471) (1.0756353,0.2882011) (1.0845415,0.2938681)
(1.0929338,0.301216) (1.1008124,0.3102483) (1.1083484,0.3211446) (1.1152849,0.3333736) (1.1220502,0.3475106)
(1.1287298,0.363708) (1.1354951,0.3823744) (1.147998,0.4222241) (1.1775425,0.5260402) (1.1863631,0.5525409)
(1.1947555,0.5735306) (1.1999793,0.5843188) (1.2052031,0.5933678) (1.2105982,0.600977) (1.2161645,0.6071288)
(1.2219878,0.6119218) (1.228068,0.6153792) (1.2312365,0.6166387) (1.2345764,0.6176132) (1.2380018,0.6182746)
(1.2415985,0.6186409) (1.2463942,0.6186729) (1.2515324,0.6182138) (1.2569275,0.6172753) (1.2627507,0.6158334)
(1.2690022,0.6138869) (1.2758531,0.6113803) (1.2915245,0.6046195) (1.3053976,0.5978821) (1.3225249,0.5890424)
(1.4292278,0.5320946) (1.4919993,0.5003171) (1.5307069,0.4816488) (1.5689864,0.4639109) (1.6068376,0.4471043)
(1.6435756,0.4315362) (1.6756893,0.4186031) (1.7055764,0.4072476) (1.7327231,0.3976643) (1.7570438,0.38988)
(1.7785385,0.3838793) (1.7884724,0.381475) (1.7978067,0.3794805) (1.8067129,0.3778579) (1.8151053,0.3766209)
(1.8231551,0.3757429) (1.8308624,0.375228) (1.8364287,0.3750802) (1.8418238,0.3751366) (1.8470476,0.3753965)
(1.8521858,0.3758672) (1.8571527,0.3765427) (1.862034,0.3774353) (1.8713684,0.379839) (1.8803602,0.3831229)
(1.8890095,0.3872911) (1.8974018,0.3923804) (1.9056229,0.398444) (1.9133302,0.4051505) (1.9210375,0.4128713)
(1.9367945,0.4317405) (1.9519522,0.4532537) (1.9903173,0.5122159) (2.0020495,0.5279113) (2.0130965,0.5404817)
(2.0199475,0.5470641) (2.0267127,0.5526251) (2.0335636,0.5573187) (2.0405858,0.5611904) (2.0477793,0.5642341)
(2.055144,0.5664653) (2.0628513,0.5679412) (2.0668762,0.5683979) (2.0709867,0.5686622) (2.0780089,0.5686844)
(2.0853736,0.5681928) (2.0931665,0.5671805) (2.1014733,0.5656311) (2.1102938,0.5635442) (2.1197138,0.5609054)
(2.1299902,0.5576399) (2.1411229,0.5537462) (2.1591922,0.5468547) (2.1806869,0.5380586) (2.2752295,0.4973116)
(2.3220725,0.4778412) (2.3456225,0.4685206) (2.3676311,0.4601827) (2.3882695,0.4527604) (2.4077089,0.4461929)
(2.424408,0.4409452) (2.4402507,0.4363686) (2.4551515,0.4324874) (2.4692815,0.4292549) (2.4826407,0.42667)
(2.4954005,0.4247004) (2.5075609,0.4233494) (2.5191218,0.4226114) (2.5294838,0.4224628) (2.5394176,0.4228289)
(2.5490089,0.4237033) (2.5584289,0.4251053) (2.567592,0.4270253) (2.5765838,0.4294764) (2.58549,0.432484)
(2.5943105,0.4360482) (2.6027885,0.4400282) (2.6112665,0.444544) (2.6289076,0.4555422) (2.6463775,0.4681824)
(2.6920216,0.5035532) (2.7062373,0.5132677) (2.7194253,0.5210484) (2.7274751,0.5251243) (2.7354393,0.5286248)
(2.7434035,0.5315888) (2.7513676,0.5340216) (2.7595031,0.5359748) (2.7678098,0.5374404) (2.7762878,0.5384201)
(2.7850227,0.5389263) (2.7932438,0.538977) (2.8018075,0.5386338) (2.8107136,0.5378936) (2.820048,0.5367476)
(2.8297249,0.535211) (2.8400013,0.5332458) (2.8508771,0.5308499) (2.8625236,0.5279854) (2.8821344,0.5226212)
(2.9049136,0.515795) (2.9878096,0.4891578) (3.0217216,0.4786768) (3.0539209,0.4695103) (3.0826947,0.4622712)
(3.1068442,0.4571227) (3.1182338,0.4550535) (3.1292809,0.4532992) (3.1399855,0.4518604) (3.1504331,0.4507273)
(3.1605382,0.4499083) (3.170472,0.4493898) (3.1806627,0.4491748) (3.1905965,0.4492948) (3.2003591,0.4497482)
(3.2099504,0.4505333) (3.219456,0.451656) (3.2289616,0.4531307) (3.2383816,0.4549438) (3.2478873,0.4571272)
(3.2568791,0.4595129) (3.2660422,0.4622514) (3.2852247,0.4688911) (3.3044073,0.4765033) (3.3557891,0.4982038)
(3.3717175,0.5041989) (3.3864469,0.5090467) (3.3953531,0.5115954) (3.404088,0.5137921) (3.4128229,0.5156782)
(3.4214722,0.5172355) (3.4302071,0.5184963) (3.4390276,0.5194576) (3.4479338,0.5201207) (3.4570113,0.5204931)
(3.4651467,0.5205806) (3.4734535,0.5204449) (3.4819315,0.5200876) (3.4906664,0.5195062) (3.5090782,0.5176536)
(3.5289458,0.5148586) (3.5488991,0.5114095) (3.5714215,0.5069579) (3.5956565,0.5017399) (3.6701602,0.4851023)
(3.6940527,0.4801616) (3.7155475,0.4760953) (3.7397825,0.4720801) (3.7624762,0.469002) (3.7839709,0.4668159)
(3.7944185,0.4660434) (3.8046093,0.4654885) (3.8154851,0.4651245) (3.8261896,0.4650074) (3.8367229,0.4651348)
(3.8472562,0.4655102) (3.8577038,0.4661319) (3.8681515,0.4670037) (3.8786847,0.4681339) (3.8893036,0.469523)
(3.9088287,0.472693) (3.929724,0.4768568) (3.950448,0.4815756) (4.0054265,0.4948577) (4.0223825,0.4985456)
(4.0379684,0.5015463) (4.0562945,0.5044884) (4.0741925,0.5066764) (4.0919193,0.5081429) (4.1099029,0.5089238)
(4.1194942,0.5090607) (4.1292567,0.509011) (4.1494669,0.5083472) (4.1707904,0.5069247) (4.1938265,0.504706)
(4.2136085,0.502361) (4.235874,0.4993704) (4.3085793,0.4885896) (4.3346984,0.4848875) (4.358334,0.4818424)
(4.38,0.4794062)};
\addplot[filledorbit] coordinates {
(0,0.4386175) (1.164094,0.4795909) (1.9753719,0.4897511) (2.6788593,0.4936586) (3.349021,0.4954719)
(4.012393,0.4964188)};
\addplot[openorbit] coordinates {
(0.4242864,0.5) (1.4927328,0.4999566) (2.2697733,0.4996405) (2.9568671,0.4991296) (3.6095555,0.4986331)
(4.24388,0.4982297)};
\draw[black!85,thin,->] (axis cs:.46,.665) -- (axis cs:.070,.711);
\node[anchor=west,inner sep=.8pt,font=\small] at (axis cs:.48,.659) {$\Gamma$};
\draw[black,line width=.85pt] (axis cs:1.22,.18) -- (axis cs:1.52,.18);
\addplot[filledorbit] coordinates {(1.283,.083)};
\addplot[openorbit] coordinates {(1.457,.083)};
\node[anchor=west,font=\small] at (axis cs:1.557,.18) {$p/\rho=10^{-2}$};
\node[anchor=west,font=\small] at (axis cs:1.557,.083) {$v_{\rm loc}^2=\tfrac12$};
\end{axis}
\end{tikzpicture}
\caption{The analogue of Figure~\ref{fig:portrait} for $T=-\rho/2$, again with infinite total mass. The circles mark radii admitting a circular orbit at the speed of the limiting cluster, $v_{\rm loc}=1/\sqrt2$ (dotted line $Q=\tfrac12-2\nu$). The first such radius is $r_\ast$. The peaks shown lie between the thin-shell bounds $1/2$ and $3/4$. Here the supremum $\Gamma$ is attained at the first peak, while Theorem~\ref{thm:main} gives $\Gamma\ge1/2$ for admissible shells with $T=-\rho/2$. As $p/\rho\to0$, the fixed point of the spiral tends to $(1/4,0)$. The limiting Einstein cluster has $2m/r\equiv1/2$, so $\Gamma=1/2$.}\label{fig:trace-flow}
\end{figure}

For the solutions in Figures~\ref{fig:portrait} and~\ref{fig:trace-flow}, $p=\eps\rho$ and $T=\alpha\rho$, with $(\alpha,\eps)=(0,10^{-3})$ and $(-1/2,10^{-2})$, respectively. As in~\cite[Sec.~5.2.1]{Riojas:2026god}, the positive equilibrium is
\[
 \nu_*=\frac{1+\alpha-\eps}{3+2\alpha+\eps^2},\qquad Q_*=\eps\nu_* .
\]
As $\eps\to0$, this equilibrium tends to $(\nu_\alpha,0)$.

In Figure~\ref{fig:portrait} the light rings occur where the solution curve crosses the dotted line $Q=1-3\nu$. By \eqref{eq:h'} and \eqref{eq:Nvars}, $h'$ has the sign of $3\nu+Q-1$. Thus, as $r$ increases, a crossing from below gives a stable light ring and the reverse crossing an unstable one.

Let $a=1+\alpha-\eps$, $b=3+2\alpha-\eps$ and $D=1-2\nu$. With dots denoting $d/dz$, \eqref{eq:dnu} and \eqref{eq:dQ} give
\[
 \dot\nu=Q/\eps-\nu,\qquad \eps D\dot Q=Q(a-b\nu-(1+\eps)Q).
\]
On the positive unstable branch from the origin $Q\sim C_0r^{a/\eps}$ as $r\to0$, so the density is bounded since $a/\eps>2$. Direct differentiation gives
\[
 V=b\int_{\nu_*}^\nu\frac{x-\nu_*}{1-2x}\,dx+Q-Q_*-Q_*\ln(Q/Q_*),\qquad
 D\dot V=-b(\nu-\nu_*)^2-\frac{1+\eps}{\eps}(Q-Q_*)^2 .
\]
The sublevel sets of $V$ in $0\le\nu<1/2$, $Q>0$ are compact and forward invariant since $\dot\nu>0$ at $\nu=0$. Hence the solution converges to the unique equilibrium there and $m(r)\sim\nu_*r$. The linearisation has trace $-1-a/(1+\eps)$ and determinant $a/(\eps(1-2\nu_*))$, giving non-real eigenvalues in both cases.

At each maximum of $\nu$, $Q=\eps\nu$ and $\dot Q=\eps\ddot\nu<0$ by uniqueness, so $\nu>\nu_*$. Since $V$ decreases along the solution and $V(\nu,\eps\nu)$ increases for $\nu>\nu_*$, successive maxima decrease.

Both solutions have infinite mass. We may follow either solution to any peak with $\nu>\nu_\alpha$. Thereafter we hold $\nu$ constant and retain $T=\alpha\rho$ while allowing $p/\rho$ to vary. Then $q=\nu$ and hence $dQ/dz\le\nu(3+2\alpha)(\nu_\alpha-\nu)/(1-2\nu)<0$ by \eqref{eq:dQ} while $Q\ge0$. At the first zero of $p$, reached at a finite radius, we match to Schwarzschild vacuum with $m$ and $p$ continuous. The resulting finite shell satisfies Theorem~\ref{thm:main} and retains the first peak, hence the same $\Gamma$. For a peak with $\nu\le\nu_\alpha$ the same continuation is not admissible, since $Q$ remains positive at every finite radius by \eqref{eq:dQ} and $m(r)=\nu r\to\infty$.
\enlargethispage{14pt}

\goodbreak
\section{The null cluster as a weak Einstein--Vlasov solution}\label{sec:nc}

The particles in the null cluster of \cite{Riojas:2026ytt} move on circular null orbits. Their radial momentum vanishes, so the distribution is singular in $w$. We use the Vlasov equation in the distributional sense and the Einstein equations almost everywhere, with no surface layer at either edge.

\begin{proposition}\label{prop:nc}
Let the metric be that of the hillingar black hole in Section~\ref{sec:HBH}, with $0<M_0<M$. For any bounded measurable $g\ge0$ on $(3M_0,3M)\times(0,\infty)$ the measure
\begin{equation}\label{eq:fNC}
 f(r,dw,L)=g(r,L)\,\delta_0(dw),
\end{equation}
extended by zero in both vacuum regions, is a stationary weak solution of the massless Vlasov equation on this metric. Wherever the following moment is finite, the matter quantities are
\[
 p=0,\qquad \rho=2p_T=\frac{\pi}{r^3}\int_0^\infty\sqrt L\,g(r,L)\,dL .
\]
If $\int_0^\infty\sqrt L\,g(r,L)\,dL=r/(12\pi^2)$ for a.e.\ $r\in(3M_0,3M)$, then the metric and $f$ together form a static, measure-valued weak solution of the massless Einstein--Vlasov system outside the horizon, with $\Gamma=2/3$.
\end{proposition}

\begin{proof}
With $\eps=\sqrt{w^2+L/r^2}$, the reduced transport field is
\[
 X=\left(\frac{w}{\eps},-\mu'\eps+\frac{L}{r^3\eps}\right),
 \qquad \operatorname{div}_{r,w}X=-\mu'\frac{w}{\eps},
\]
cf.\ \cite[Eq.~(2.4)]{Andreasson:2021lsh}. At $w=0$ and $L>0$, the second component is $-\eps(\mu'-1/r)$, which vanishes throughout the layer by \eqref{eq:NC}. Thus every $(r,0,L)$ there is a fixed point and both $X$ and its divergence vanish $f$-a.e. Consequently
\[
 \int \operatorname{div}_{r,w}(\varphi X)\, f(r,dw,L)\,dr\,dL=0
\]
for every compactly supported $C^1$ test function in $r>2M_0$ away from zero momentum. This is the weak form of $X\cdot\nabla_{r,w}f=0$. There is no flux across the edges since $w\,\delta_0(dw)=0$.

Substitution in \eqref{eq:matter} with $\eps=\sqrt L/r$ gives the stated moments. The normalisation of $g$ yields $\rho=1/(12\pi r^2)$, as required by \eqref{eq:NC}. The matching in Section~\ref{sec:HBH} excludes any distributional surface stress. For example, take $g(r,L)=r\psi(L)/(12\pi^2)$ with $\psi\in C_c^\infty((0,\infty))$, $\psi\ge0$ and $\int_0^\infty\sqrt L\,\psi(L)\,dL=1$.
\end{proof}

The Dirac mass in \eqref{eq:fNC} allows $\rho>0$ with $p=0$, which is impossible for an ordinary distribution function by Corollary~\ref{cor:vlasov}. Moreover, the equality profile requires $M_0>0$ by Theorem~\ref{thm:main}. The regular-centre question in Section~\ref{sec:disc}(1) therefore concerns a different class. For other steady states outside the ansatz $f=\Phi(E,L)$ see \cite{Schaeffer}.

\section{A sharp lower bound for the Hawking temperature}\label{sec:temp}

We set $\hbar=k_B=1$. At fixed total mass, adding an infinitesimal shell outside the local photon sphere raises $T_\infty$ to first order~\cite[Sec.~5.4]{Riojas:2026god}. For finitely many mechanically stable thin shells with surface sound speed at most the speed of light, it was shown in~\cite[Sec.~5.3.1]{Riojas:2026god} that $T_\infty>1/(8\pi M)$, with the hillingar black hole attaining equality in the continuum limit. See also \cite{Riojas:2026mfu} for traceless shells. For a shell of finite thickness we obtain the following bound without a stability assumption.

\begin{proposition}\label{prop:temperature}
Let a finite admissible shell surround a Schwarzschild black hole of mass $M_0>0$. Suppose $p\ge0$ and $T\le0$ a.e. Then the Hawking temperature measured at infinity satisfies
\[
 T_\infty\ge\frac{1}{8\pi M},
\]
with equality if and only if the shell is the null cluster, in which case the spacetime is the hillingar black hole.
\end{proposition}

\begin{proof}
With $\mu(\infty)=0$, write $e^{2\mu}=C(1-2M_0/r)$ in the inner vacuum region. The time normalisation gives $T_\infty=\sqrt C/(8\pi M_0)$. At the two edges $(\mu+\lambda)(R_0)=\ln\sqrt C$ and $(\mu+\lambda)(R_1)=0$. Since $\nu>0$ on the closed shell, we may set
\[
 F=\ln(m/M_0)-(\mu+\lambda)-Q/\nu .
\]
By \eqref{eq:lambda} and \eqref{eq:mu'}, $d(\mu+\lambda)/dz=(q+Q)/(1-2\nu)$. Using \eqref{eq:dnu} and \eqref{eq:dQ} we find a.e.
\[
 \frac{dF}{dz}
 =\frac{qQ}{\nu^2}+\frac{Q(q+Q)}{\nu(1-2\nu)}-\frac{4\pi r^2 T}{\nu}\ge0 .
\]
Since $Q$ vanishes at both edges,
\[
 0\le F(R_1)-F(R_0)=\ln(M/M_0)+\ln\sqrt C=\ln(8\pi M T_\infty).
\]
Equality forces $Q\equiv0$ and $T=0$ a.e. Proposition~\ref{prop:upper} then gives $\Gamma\le2/3$, and Theorem~\ref{thm:main} identifies the null cluster. Conversely, for that cluster $dF/dz=0$.
\end{proof}

\goodbreak
\section{Discussion and open problems}\label{sec:disc}

\begin{enumerate}
\item \emph{The regular-centre threshold.} What is the infimum of $\Gamma$ over nontrivial, compactly supported static solutions of the massless Einstein--Vlasov system with a regular centre and an ordinary distribution function? Corollary~\ref{cor:vlasov} gives $\Gamma>2/3$ for each solution. The numerical studies \cite{Andreasson:2015agw,Akbarian:2014gna} and \cite{Gundlach:2016noy} suggest lower thresholds of about $0.8$ and $0.7$, respectively, for the families considered there.

\item \emph{Convergence to the null cluster.} The nested thin shells of~\cite[Eqs.~(5.77)--(5.79)]{Riojas:2026god} give $m(r)=r/3$ in the continuum limit. For fixed $0<M_0<M$, which choices of the cutoffs in \eqref{eq:ansatz} allow a sequence of massless Einstein--Vlasov layers with $m(r)\to r/3$ uniformly on $I=[3M_0,3M]$? This would imply $p\to0$ uniformly. Indeed, $Q(3M_0)=0$ by Lemma~\ref{lem:edge}, and integrating \eqref{eq:dQ} with $B\ge0$ and $q=m'$ gives
\[
 0\le Q(r)\le\frac{M-M_0}{3M_0}\sup_I\frac{|1-3\nu|}{1-2\nu},\qquad r\in I .
\]

\item \emph{Stability.} Corollary~\ref{cor:photon} concerns null geodesics in a fixed metric. In the Einstein--Vlasov system the distribution and the metric evolve together. Does the linearisation about a shell of Proposition~\ref{prop:A21} admit an exponentially growing spherically symmetric mode? Numerical evolutions as in \cite{Andreasson:2006gx} could help address this question. For radial stability of infinitely thin shells see \cite{Brady:1991np} and \cite[Sec.~4]{Riojas:2026god}.

\item \emph{Charged shells.} For regular charged spheres under the hypotheses of \cite{Andreasson:2008xw}, a sharp upper bound is known for the gravitational mass $m_g(r)=m(r)+\mathcal Q(r)^2/(2r)$, where $\mathcal Q(r)$ is the enclosed charge. What charge-dependent lower bound on $2m/r$ holds for the Hawking mass $m$ if the material trace satisfies $T_{\rm mat}\ge\alpha\rho_{\rm mat}$ and the material radial pressure vanishes at the edges? Here $e^{-2\lambda}=1-2m/r$, so in an exterior Reissner--Nordstr\"om region of charge $\mathcal Q$ one has $m(r)=M-\mathcal Q^2/(2r)$. The electromagnetic stress has zero trace and radial pressure $-\mathcal Q^2/(8\pi r^4)$, which need not vanish at a material edge.
\end{enumerate}

\section*{Acknowledgements}
H.~Andr\'easson gratefully acknowledges support from the Swedish Research Council (grant no.~2025-05295). M.~Riojas likewise acknowledges support from the Gravity, Spacetime, and Particle Physics (GRASP) Initiative at Harvard University. He thanks M.~J.~Strassler for the collaboration on \cite{Riojas:2026ytt,Riojas:2026mfu} and for many essential discussions that shaped \cite{Riojas:2026god}.

\section*{Use of artificial intelligence}
We developed the original physical argument for Theorem~\ref{thm:main}. We used GPT (OpenAI) and Claude (Anthropic) to assist with literature checks, calculations, and drafting and revising the manuscript. We take responsibility for the results and their presentation.

\bibliographystyle{amsplain}
\bibliography{ref}

\end{document}